\documentclass[10pt,aps,prb,amsmath,amssymb,twocolumn,floatfix,showpacs,nofootinbib,longbibliography]{revtex4-2}
\usepackage{float}
\usepackage{braket}
\usepackage[dvipsnames]{xcolor}
\usepackage{subfigure}
\usepackage[colorlinks=true,linktoc=page,linkcolor=blue,citecolor=blue,urlcolor=blue]{hyperref}
\usepackage{orcidlink}
\usepackage[T1]{fontenc}
\usepackage{newtxtext}  
\usepackage[normalem]{ulem}
\newcommand{\vect}[1]{\boldsymbol{\mathrm{#1}}}

\mathchardef\mhyphen="2D % Define a "math hyphen"

\newcommand{\dd}{\mathrm{d}}
\newcommand{\cH}{\mathcal H}
\newcommand{\non}{\nonumber}  
\allowdisplaybreaks
\usepackage{comment}

\usepackage{silence}
\begin{document}
%=============START of MAIN PAPER===============

\title{Phase-rigid superconductivity in short nanowires due to non-Hermitian skin effect}

\author{Arnob~Kumar~Ghosh\,\orcidlink{0000-0003-0990-8341}}
\email{arnob.ghosh@physics.uu.se}
\affiliation{Department of Physics and Astronomy, Uppsala University, Box 524, 
751 20 Uppsala, Sweden}

\author{{Annica~M.~Black-Schaffer}\,\orcidlink{0000-0002-4726-5247}}
\affiliation{Department of Physics and Astronomy, Uppsala University, Box 524, 
751 20 Uppsala, Sweden}

%---------------------
\begin{abstract}
One of the most spectacular effects in non-Hermitian (NH) systems is the NH skin effect, causing a macroscopic pile-up of states at a system's boundary.  
The critical NH skin effect (cNHSE) arises when an exponentially small coupling between oppositely localized skin states profoundly modifies the spectrum. We utilize this phenomenon to dramatically enhance superconductivity. 
Considering the example of a one-dimensional NH nanowire proximity-coupled to a conventional $s$-wave superconductor with induced pairing $\Delta$, we show that electrons and holes accumulate at opposite ends, with the cNHSE dramatically amplifying the induced superconducting properties of the wire.
Specifically, beyond a crossover scale, exponentially small in the wire length, we find a large point gap protecting the superconducting state from excitations
and a strong bulk phase rigidity guaranteeing superconducting coherence. As a consequence, the nanowire carries a Josephson current far larger than that of a Hermitian nanowire with the same length and induced pairing. 
Non-Hermiticity thus replaces the coherence length $\xi\propto1/\Delta$, which limits phase rigidity in a Hermitian nanowire, with a crossover length $N_c$ that grows only logarithmically with $1/\Delta$. This reduces the length required for phase-rigid superconductivity by orders of magnitude for weak pairing. Our work establishes NH effects as a resource for superconductivity and more generally opens a route to controlling quantum phase coherence.
\end{abstract}
%---------------------

\maketitle

%-------------------------
%\section{Introduction}
%-------------------------
A non-Hermitian~(NH) description emerges when a system exchanges particles or energy with its environment through gain or loss~\cite{KawabataPRX2019, AshidaAP2020, BergholtzRMP2021, OkumaAnnualRev2023}. NH systems exhibit exotic phenomena without Hermitian counterparts, such as exceptional points~\cite{TonyLeePRL2016, Hodaei2017, Ghatak2019, AshidaAP2020, DennerNatComm2021, BergholtzRMP2021, SayyadPRR2022, OkumaAnnualRev2023, BanerjeeJPCM2023}, breakdown of conventional bulk-boundary correspondence~\cite{YaoSPRL2018, BergholtzRMP2021, OkumaAnnualRev2023}, and, especially, the NH skin effect~(NHSE)~\cite{LeePRB2019, OkumaPRL2020, BergholtzRMP2021, OkumaAnnualRev2023, BanerjeeJPCM2023}: the boundary accumulation of an extensive number of eigenstates, observed across diverse platforms~\cite{HelbigNP2020, XiaoNP2020, WeidemannScience2020, GhatakPNAS2020, LiangPRL2022}. 
Coupling two sectors with opposite skin effects yields the critical NHSE~(cNHSE)~\cite{LiNC2020, YokomizoPRB2021, QinPRB2023}, in which even an exponentially weak coupling drastically changes the energy spectrum under open boundary conditions~(OBC).

\begin{figure}[htb]
    \centering
    \includegraphics[width=0.3\textwidth]{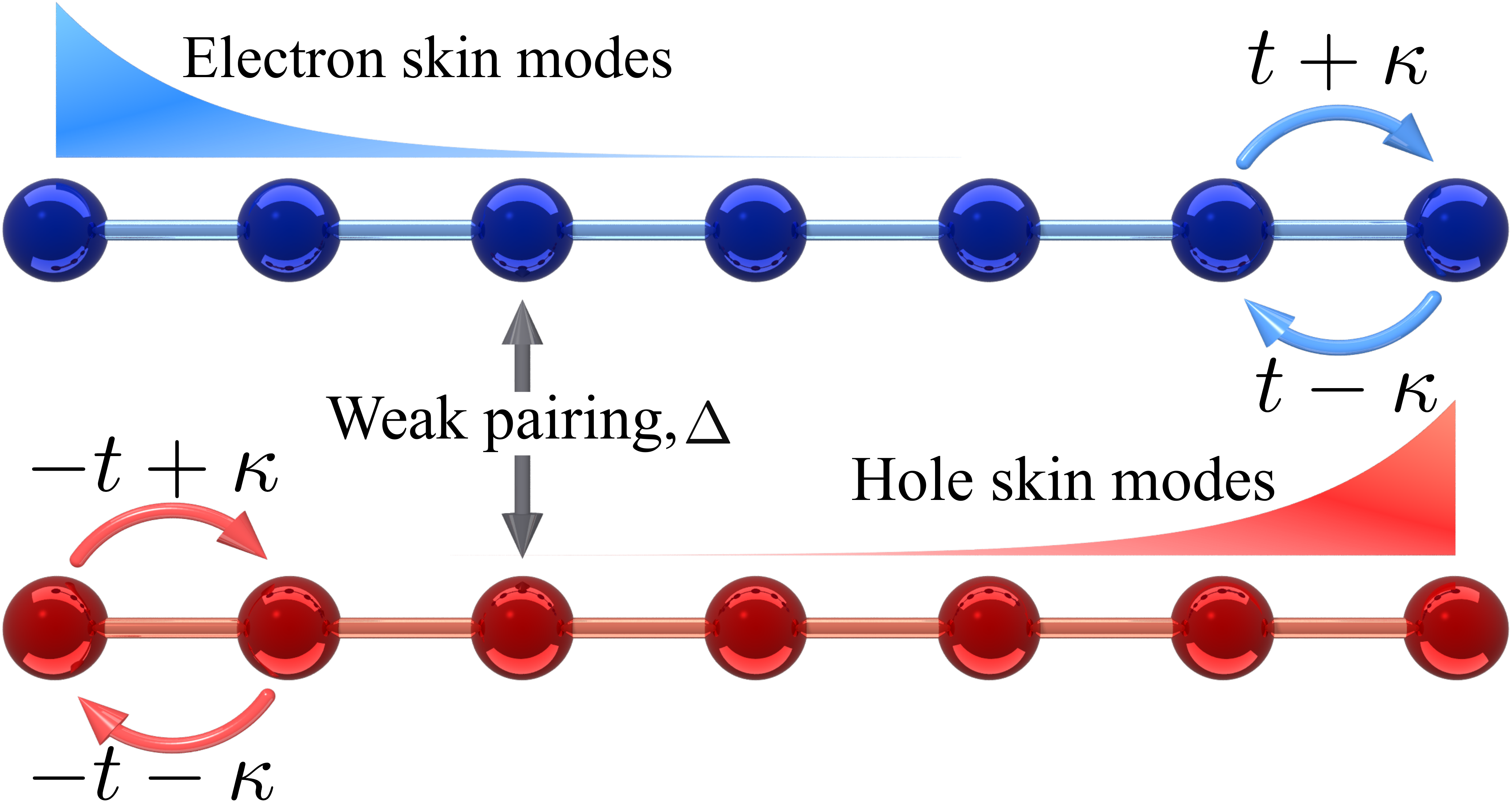}
    \caption{Schematic representation of a 1D nanowire where electrons (blue) hop with energy $t \pm \kappa$ (blue arrows) and holes (red) with $-t \pm \kappa$ (red arrows), so that their skin modes are localized at the left and right ends, respectively. A weak on-site pairing $\Delta$ couples the two sectors. 
    }
    \label{Fig:Schematics}
\end{figure}

In this work, we start with the observation that superconductors with spin-independent non-reciprocal hopping naturally host the cNHSE.
In the Bogoliubov-de Gennes (BdG) description, electrons and holes accumulate at opposite ends at finite non-reciprocal hopping; see Fig.~\ref{Fig:Schematics} for an illustration. This is a $\mathbb{Z}_2$ NHSE enforced by the particle-hole symmetry~\cite{LiJPCM2023, JiPRB2024, WangPRB2025, RajPRB2026}, with superconducting pairing naturally coupling the two skin sectors~\cite{ZhangCSPRB2021}. The resulting cNHSE has previously been shown to reshape the spectrum and remove the skin effect at strong pairing~\cite{ZhangCSPRB2021}, also in an infinitely long nanowire~\cite{Ardonne2025}. It has also been shown to yield Majorana modes at a weak Zeeman field for spin-dependent non-reciprocity in an $s$-wave superconductor~\cite{OkumaPRL2019, ZhangPRB2025} or in a spinless Hatano-Nelson-Kitaev chain~\cite{AroucaPRBL2023,xu2025excitonicskineffect}. 
However, these works have focused only on spectral and topological properties, whereas a superconductor is defined not by its spectral gap but by its phase rigidity~\cite{ScalapinoPRB1993, EmeryNature1995}, which underlies both the supercurrent and the Josephson effect, and is a unique quantum phase-coherent phenomenon. In NH superconductors, the phase response has so far been studied in the bulk~\cite{PengHePRA2021, TamuraPRB2025} and in Josephson junctions coupled to reservoirs~\cite{CayaoPRBL2024, CayaoPRB2024-2, CapecelatroPRB2026}, but never taking into account the cNHSE, which only acts in finite open systems, exactly where phase rigidity is so easily lost.

% %~~~~~~~~~~~~~~~~~~~~~~~~~~~~~~~~~~~~~~~~~~~~~~~~~~~~~~~~~
% %~~~~~~~~~~~~~~~~~~~~~~~~~~~~~~~~~~~~~~~~~~~~~~~~~~~~~~~~~
% %~~~~~~~~~~~~~~~~~~~~~~~~~~~~~~~~~~~~~~~~~~~~~~~~~~~~~~~~~
% %~~~~~~~~~~~~~~~~~~~~~~~~~~~~~~~~~~~~~~~~~~~~~~~~~~~~~~~~~

The question of phase rigidity, and hence superconductivity, is most pressing for short one-dimensional~(1D) nanowires, where pairing $\Delta$ must be proximity-induced by a parent superconductor. Due to the finite nanowire length, its energy spectrum is discrete and thereby the wire is only phase rigid when $\Delta$ is larger than the nanowire level spacing $\delta \varepsilon$. This is in line with Anderson's criterion for small superconducting grains~\cite{AndersonJPCS1959}, such that a Hermitian nanowire shorter than the coherence length $\xi \propto 1/\Delta$ is not phase rigid. Hence, the weaker the pairing, or coupling to the parent superconductor, the longer the wire must be. 

In this work, we show that non-reciprocity dramatically changes the physics: it amplifies the effective pairing between the electron and hole skin modes exponentially and, most importantly, induces phase rigidity even for very short wires. In particular, we find a closed analytic form for a crossover scale $\Delta_c$, exponentially small in the nanowire length $N$, above which a large point gap develops, protecting the condensate against quasiparticle excitations. 
We also formulate a real-space, bond-resolved phase stiffness for the finite NH nanowire. We find that phase stiffness develops in the whole wire at the same scale $\Delta_c$ and quickly approaches that of a clean superconductor of infinite length. In fact, $\Delta_c$ takes over the role of the level spacing $\delta \varepsilon$ in short wires, or equivalently, the associated crossover length $N_c$ replaces $\xi$. Since $N_c$ grows only logarithmically as $\Delta$ decreases, the nanowire stays phase rigid for lengths many orders of magnitude shorter than $\xi$ for weak pairing. We show that this gives rise to a measurable Josephson current that far exceeds that of a Hermitian nanowire of the same length and pairing. 
Our results establish the profound influence of NH effects on superconductivity, on both its energy gap and phase rigidity, and, more generally, open an avenue for harnessing NH effects for radically improved ordering and quantum phase coherence.

%============================================
%\vspace{5mm}
%\noi \textbf{\Large Results}
%\vspace{1mm}
%============================================

% %~~~~~~~~~~~~~~~~~~~~~~~~~~~~~~~~~~~~~~~~~~~~~~~~~~~~~~~~~
% %~~~~~~~~~~~~~~~~~~~~~~~~~~~~~~~~~~~~~~~~~~~~~~~~~~~~~~~~~
\begin{figure*}
    \centering
    \includegraphics[width=0.78\textwidth]{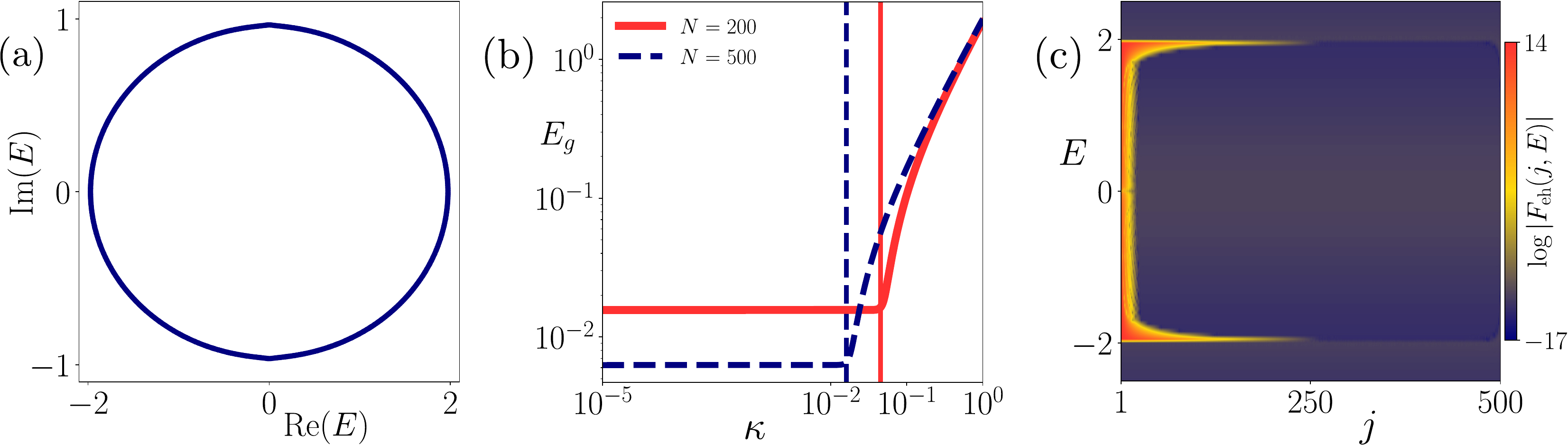}
    \caption{(a) OBC spectrum in the complex energy plane ${\rm Re}(E)\mhyphen {\rm Im}(E)$ showing a point gap. (b) Point gap $E_g$ as a function of $\kappa$ for $N=200$ (solid red) and $N=500$ (dashed blue), with vertical lines marking $\kappa_c$. (c) Energy- and position-resolved pair amplitude $F_{eh}$, with colorbar for $\log \lvert F_{eh} (j,E)\rvert$. Here, $\Delta=10^{-5}$, while $\kappa=0.5$, $N=500$, and $\Delta_c \simeq 3.5 \times 10^{-120}$ in (a,c), and $\Gamma=10^{-3}$ in (c).
    }
    \label{Fig:swaveSpectral}
\end{figure*}
% %~~~~~~~~~~~~~~~~~~~~~~~~~~~~~~~~~~~~~~~~~~~~~~~~~~~~~~~~~
% %~~~~~~~~~~~~~~~~~~~~~~~~~~~~~~~~~~~~~~~~~~~~~~~~~~~~~~~~~

{\it System.---}
We consider a 1D nanowire consisting of $N$ sites with hopping amplitude $t$ together with a (small) non-reciprocal hopping $\kappa$ and proximity-induced $s$-wave pairing $\Delta$ as
\begin{align}
    H\!=\!\! \sum_j \left( \Psi_j^\dagger T_+ \Psi_{j+1} \!+\! \Psi_{j+1}^\dagger T_- \Psi_j \!+\! \Delta  \Psi_j^\dagger \tau_x \Psi_j\right)\!\equiv\!   \vect{\Psi}^\dagger \mathcal{H} \vect{\Psi},
    \label{Eq:ModelHam}
\end{align}
where $T_\pm= \left(t \tau_z  \pm \kappa \tau_0 \right)$ and $\Psi_j=\left(c_{j \uparrow},c_{j \downarrow}^\dagger\right)^T$ is a Nambu spinor consisting of electron annihilation (creation) operators $c_{j \sigma}$ ($c_{j \sigma}^\dagger$) at lattice site $j$ with spin $\sigma=\uparrow,\downarrow$. The Pauli matrices $\vect{\tau}$ act in particle-hole space. The $2N \times 2N$ BdG matrix $\mathcal{H}$ satisfies particle-hole symmetry $\tau_y\mathcal{H}^T\tau_y=-\mathcal{H}$, time-reversal symmetry $\tau_0\mathcal{H}^*\tau_0=\mathcal{H}$, and chiral symmetry $\tau_y\mathcal{H}^\dagger\tau_y=-\mathcal{H}$, leading to eigenvalues appearing in quartets $\{E,-E,E^*,-E^*\}$~\cite{KawabataPRX2019}. The Hamiltonian also satisfies the mirror-chiral symmetry $\chi \mathcal{H} \mathcal{\chi}^{-1}=-\mathcal{H}$, where $\chi=\Pi \otimes \tau_y$ with the site-reflection operator $\Pi: j \rightarrow N+1-j$. 

Since $T_+={\rm diag}(t_s,-t_w)$ with $t_s=t+\kappa$ and $t_w=t-\kappa$, the electron sector represents a Hatano-Nelson chain~\cite{HatanoPRL1996} with hopping $t_s~(t_w)$ to the right~(left), while the hole sector exhibits a reversed non-reciprocity, see Fig.~\ref{Fig:Schematics}. We define $\tilde{t}=\sqrt{t^2-\kappa^2}$ and $\tanh \eta=\kappa/t$, such that $e^{2\eta}=t_s/t_w$. We then introduce a similarity transformation $\mathcal{S}=\oplus_j e^{-\alpha_j\tau_z}$ with $\alpha_j=\eta j$, which moves the non-reciprocity from the kinetic term into the pairing~\cite{HatanoPRL1996}
\begin{align}
    \mathcal{S}^{-1} \cH \mathcal{S}=\tilde{\cH}=\tilde{\cH}_0+\tilde{\cH}_\Delta,
    \label{Eq:Similarity}
\end{align}
where $\tilde{\cH}_0$ is a Hermitian nanowire with hopping $\tilde{t}$, and $\tilde{\cH}_\Delta \! = \! \Delta \oplus_j e^{2 \alpha_j\tau_z}\tau_x$, see Supplemental Material~(SM) for more details~\cite{supp}. At $\Delta=0$, the spectrum of the system matches that of $\tilde{\cH}_0$, and thus is real. The skin profiles are then contained in $\mathcal{S}$, and the eigenvectors are the standing waves of $\tilde{\cH}_0$ multiplied by $e^{\mp\eta j}$ in the electron and hole components, such that electron (hole) components are localized at the left (right). Thus, at $\Delta=0$ every electron state is degenerate with a hole level localized at the opposite end for $\kappa \neq 0$. The mirror-chiral symmetry $\chi$ relates electron density at site $j$ to that of a hole at site $N+1-j$, which also holds for $\Delta\neq0$. Next, turning on $\Delta \neq 0$, the factors $e^{\pm 2 \alpha_j}$ in $\tilde{\cH}_\Delta$ allow the pairing to couple each electron level to its degenerate hole partner at the opposite end. Since a strictly 1D nanowire cannot develop long-range superconducting order of its own, as phase fluctuations destroy it~\cite{HohenbergPRB1967}, we consider superconductivity induced by the proximity effect from a parent superconductor~\cite{StanescuPRB2013}. Thus, we keep $\Delta$ as a fixed, effective parameter throughout the main text, while in the SM~\cite{supp} we provide a fully self-consistent treatment of the nanowire-parent superconductor system. Further, we use $t=1$ as the unit of energy and keep $\kappa < t$, i.e.~below the exceptional points at $\kappa = \pm t$.
Our numerical results are valid for a finite chemical potential in the nanowire, but since we do not find any closed analytical forms in that case, we consider half-filling.

{\it Point gap and crossover scale.---}
At $\Delta=0$, the eigenenergies of $\mathcal{H}$ are $E_m=\pm 2 \tilde{t} \cos q_m$ with $q_m=m\pi/(N+1)$, and $m=1,2,3,\cdots,N$. For even $N$, this finite system has a small line gap set by the level spacing $\delta \varepsilon$, while the gap is zero for odd $N$. For $\Delta\neq0$, $q$ becomes complex, and for sufficiently large $\Delta$ the eigenenergies form a loop in the complex plane, enclosing $E=0$~(see SM \cite{supp}). Hence, a point gap $E_g=\min_{n} \lvert E_n\rvert $ opens up in the spectrum. The point gap quickly becomes large, as illustrated in Fig.~\ref{Fig:swaveSpectral}(a) for the diminishingly small $\Delta = 10^{-5}$, establishing a large quasiparticle gap protecting the condensate.

The point gap grows smoothly out of the finite-size gap, set by the level spacing, and becomes large above a crossover scale $\Delta_c$, defined as when the energy levels near $E=0$ start to leave the real axis and form a distinguishable loop. The resulting point gap grows as $\ln(\Delta/\Delta_c)$, with (see SM~\cite{supp})
\begin{align}
  \Delta_c(\kappa,N)&=\frac{2t\kappa}{t_s}e^{-\eta N}.
  \label{Eq:CriticalDelta}
 \end{align}
Alternatively, we can define the crossover length $N_c=(1/\eta) \ln \left[2t \kappa/(t_s \Delta) \right]$ or, equivalently, the crossover non-reciprocity $\kappa_c$. Such a crossover length $N_c$ has been obtained before in artificially coupled Hatano-Nelson systems~\cite{YokomizoPRB2021, QinPRB2023}. Here, the pairing naturally provides the necessary coupling for a large energy gap to appear, and as we show below, this length also controls the superconducting phase rigidity of the nanowire. In Fig.~\ref{Fig:swaveSpectral}(b) we illustrate how the crossover scale marks the onset of a large point gap, by plotting $E_g$ as a function of $\kappa$ for $N=200$ (red) and $N=500$ (dashed blue), for diminishingly small $\Delta=10^{-5}$. As seen, longer nanowires reach the crossover at a smaller $\kappa$, or equivalently, a smaller $\Delta$ for fixed $\kappa$. 

For $N\to\infty$ at finite  $\Delta$ the spectrum can be represented in momentum space as $E^\infty(k)=2i\kappa\sin k\pm\sqrt{4t^2\cos^2k+\Delta^2}$ and the point gap is 
$E_g^\infty=\sqrt{4\kappa^2+\Delta^2}$. Thus, for a small $\Delta$, the point gap only depends on non-reciprocity, $E_g^\infty \simeq 2 \kappa$, and as $\Delta$ increases, it can also open up a line gap along the real axis. However, for $\Delta=0$, the system stays gapless in the limit $N\to\infty$. Thus, the limits do not commute: $ \lim_{\Delta \to 0} \lim_{N \to \infty} E_g = 2\kappa \neq 0= \lim_{N \to \infty} \lim_{\Delta \to 0}  E_g$ when $\kappa \neq 0$, which is a hallmark of the cNHSE~\cite{OkumaPRL2019, LiNC2020}.

{\it Pair amplitude.---}
Next, we turn to the pairing-induced electron-hole correlations, which are encoded in the local anomalous Green's function: $F_{eh}(j,E)=\left[ \left( E + i \Gamma - \cH \right)^{-1} \right]_{(j,e),(j,h)}$, extracted at site $j$ and energy $E$, where $\Gamma>0$ is a small broadening parameter. 
In Fig.~\ref{Fig:swaveSpectral}(c), we plot $\lvert F_{eh}(j,E) \rvert$ for diminishingly small $\Delta = 10^{-5}$ as a function of site and energy, revealing that the electron-hole correlations are many orders of magnitude larger than $\Delta$ and highly concentrated near the left edge, where the electron skin modes are also localized.  
The edge-localization and the large amplitude follow from the similarity transformation $\mathcal{S}$ in Eq.~\eqref{Eq:Similarity}, which multiplies the electron-hole (hole-electron) entries of the onsite pairing $\Delta$ at site $j$ by $e^{2\eta j}$ ($e^{-2\eta j}$). This results in $F_{eh}(j,E)=e^{-2\eta j}\tilde F_{eh}(j,E)$, where $\tilde F_{eh}$ is the
anomalous Green's function of $\tilde{ \cH}$ [Eq.~\eqref{Eq:Similarity}]. 
%The factor $e^{-2\eta j}$ localizes $F_{eh}$ at the left edge, with $\tilde F_{eh}$, containing the pairing $\Delta$, setting the amplitude. 
To lowest order in $\Delta$, this means that the pairing at site $j'$ contributes to $F_{eh}(j,E)$ with the factor $e^{2\eta(j'-j)}$: a hole leaves site $j$, the on-site pairing converts it into an electron at $j'$, and an electron returns to $j$~(see SM~\cite{supp}). This factor is the largest, $e^{2\eta(N-1)}$, for the pair amplitude $F_{eh}(j,E)$ at the left end, with pairing $\Delta$ supplied at the right end, and it arises entirely because electrons and holes exhibit opposite skin modes, a unique NH effect, present even at small $\kappa$. By the mirror-chiral symmetry, the hole-electron correlation $F_{he}$ is instead concentrated at the right edge. 

We note that the large $\lvert F_{eh} \rvert$, even for diminishingly small $\Delta$, measures how strongly the non-reciprocal nanowire amplifies the pairing and is thus a property of the skin modes, not of the strength of the pairing itself, as the pairing term only couples the electron and hole skin modes. In fact, the pairing also effectively closes the open nanowire, such that the skin effect becomes fragile~\cite{GuoPRL2021}. This diminishing skin effect becomes pronounced at $\Delta>\Delta_c$, leading to the amplitude $\lvert F_{eh} \rvert$ decreasing at the edge, while its bulk value grows. 
%When $\Delta\gtrsim\Delta_c$, the pairing hybridizes the two skin sectors, but then the skin localization of the eigenstates weakens as $\Delta$ increases. 
%At the same time, the amplitude $\lvert F_{eh} \rvert$ at the edge decreases, while its bulk value grows. 
When $\Delta$ is sufficiently large, the skin modes become extended and $\lvert F_{eh} \rvert$ becomes nearly uniform in the bulk, approaching its value in a Hermitian nanowire $\Delta$ (see SM~\cite{supp} for illustration). A large edge value of $\lvert F_{eh} \rvert$ is thus a signature of skin-mode edge amplification, not of effective pairing throughout the wire.%: it decreases once the pairing becomes effective at $\Delta \gtrsim \Delta_c$.

{\it Phase stiffness.---}
Although the cNHSE strongly enhances the point gap and pair amplitude at the edges, these alone do not establish superconductivity in the nanowire~\cite{ScalapinoPRB1993, EmeryNature1995}.
For this, we also have to establish phase rigidity across the nanowire. To probe phase rigidity in the finite nanowire, we evaluate the bond-resolved phase stiffness $K_j$ under the application of a uniform vector potential along the nanowire. The vector potential can be encoded as a Peierls phase $(\phi_j=\phi)$ in the hopping block: $T_+^\phi= T_+e^{i\phi\tau_z}$ and $T_-^\phi= e^{-i\phi\tau_z}T_-$. The pairing term in the nanowire is unaffected by the vector potential, as it stems from the parent superconductor, which is not under the influence of the vector potential.

Using the left and right eigenstates $(\psi^{L,R})$ of $\cH(\phi)$, with $\braket{\psi_m^L|\psi_n^R}=\delta_{mn}$, we can define the bond current $J_j$ between sites $j$ and $j+1$~\cite{CovaciPRB2006, BlackSchafferPRB2008} and the phase stiffness $K_j$~\cite{FisherPRA1973, ScalapinoPRB1993} as 
\begin{align}
  J_j=&-{\rm Im}\sum_{{\rm Re}(E_n)<0} \!\!\!\left[\psi^{L\dagger}_{n,j}\,\tau_zT_+^{\phi}\,\psi^R_{n,j+1}\!-\!\psi^{L\dagger}_{n,j+1}\,\tau_zT_-^{\phi}\,\psi^R_{n,j}\right]\!,  \nonumber \\
   K_j=&\frac{\dd J_j}{\dd\phi}\Big|_{\phi\to0}. \label{Eq:PhaseStiffness}
\end{align}
We note that for an isolated open nanowire with intrinsic pairing, $K_j$ vanishes for any $\kappa$, since the pairing phase can then wind to absorb $\phi$, or, equivalently, a uniform vector potential is a pure gauge under OBC.
A 1D nanowire is, however, superconducting only by proximity, and its phase is then fixed by the parent superconductor. Thus, $K_j$ signifies how rigidly the pairing of the nanowire is locked to that of the parent superconductor. 
In the SM~\cite{supp}, we additionally solve self-consistently for superconductivity in the parent superconductor, thus allowing its superconducting phase to relax, and find that the nanowire stiffness still approaches that reported below, when assuming a fixed $\Delta$.

\begin{figure}
    \centering
    \includegraphics[width=0.49\textwidth]{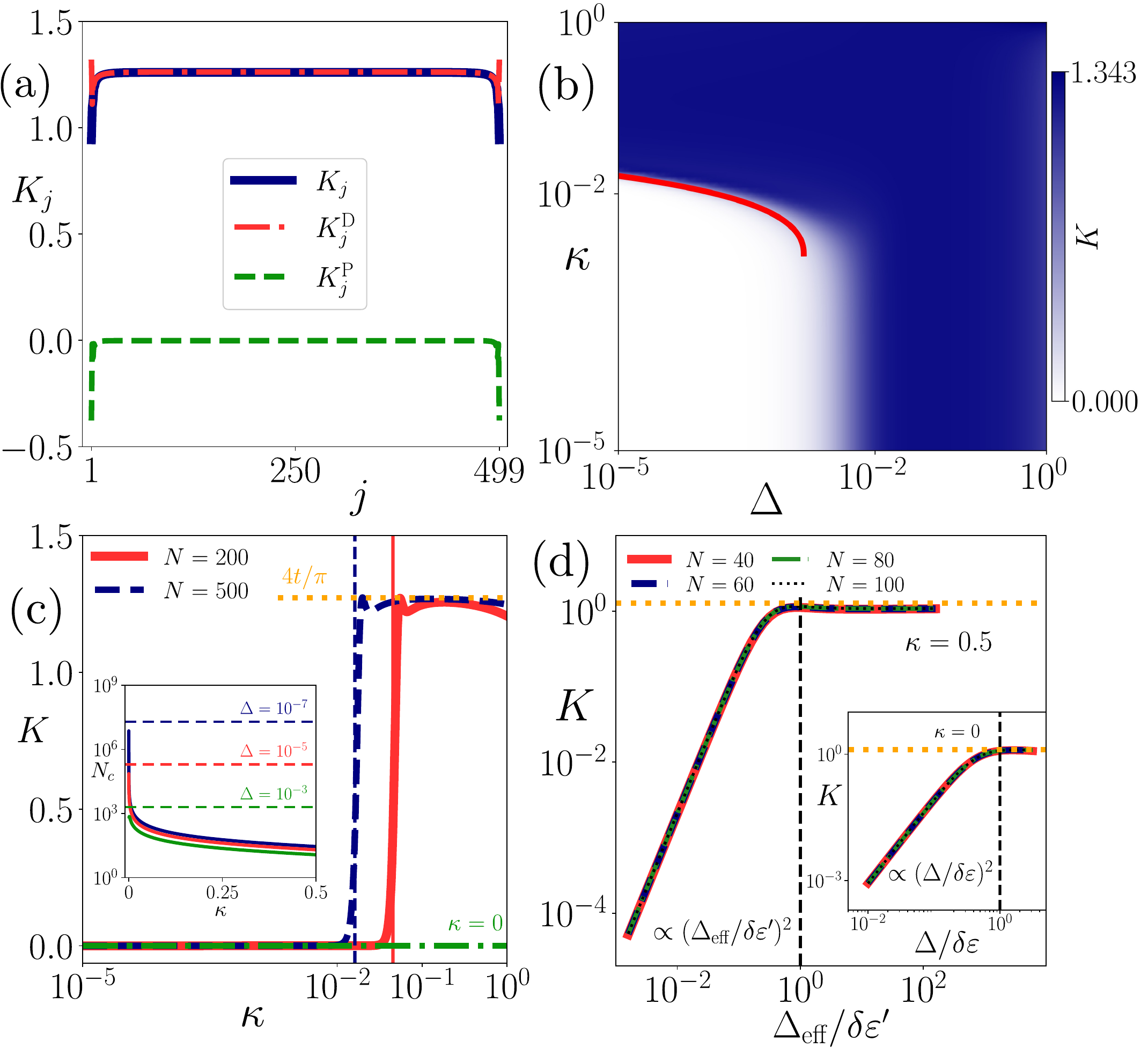}
    \caption{(a) Bond-resolved phase stiffness: Total $K_j$ (blue), diamagnetic $K_j^{\rm D}$ (red), and paramagnetic $K_j^{\rm P}$ (green) parts. Here, $\Delta=10^{-5}$, $\kappa=0.5$, and $N=500$. (b) Bulk phase stiffness $K$ in the $\Delta \mhyphen \kappa$ plane for $N=500$. Red curve marks the crossover scales $\Delta_c,\kappa_c$ of Eq.~\eqref{Eq:CriticalDelta}. (c) Bulk $K$ as a function of $\kappa$ for $\Delta=10^{-5}$ [left edge of (b)] for $N=200$ (solid red) and $N=500$ (dashed blue), with vertical lines marking $\kappa_c$. Horizontal orange dotted and green dash-dotted lines represent $K$ for a bulk Hermitian superconductor and a Hermitian ($\kappa=0$) nanowire with $N=500$, respectively. 
    Inset shows $N_c$ as a function of $\kappa$ for $\Delta=10^{-3}$ (green), $10^{-5}$ (red), and $10^{-7}$ (blue), with horizontal lines marking the coherence length $\xi$ of the Hermitian nanowire.  (d) Data collapse of the bulk phase stiffness $K$ as a function of its control parameter $\Delta_{\rm eff}/\delta \varepsilon'$ for several different $N$ at $\kappa=0.5$. Inset shows $K$ for a Hermitian nanowire ($\kappa=0$) as a function of its control parameter $\Delta/\delta\varepsilon$. Vertical dashed lines mark control parameter equal to $1$, horizontal dotted orange lines mark $K=4t/\pi$ of a bulk Hermitian superconductor.
    }
    \label{Fig:swaveCurrentResponse}
\end{figure}

At $\Delta=0$, the uniform twist $\phi$ is removed by the transformation $\mathcal{S}$ in Eq.~\eqref{Eq:Similarity}, but with $\alpha_j=\eta j+i \sum_{j'<j}\phi_{j'}$, so that $K_j\equiv0$ at all sites $j$ and any $\kappa$, as expected. For $\Delta\neq0$, $\mathcal{S}$ moves the twist also into the pairing, where it costs energy. Thus, a nonzero phase stiffness may arise from pairing. We find $K_j$ to be nearly uniform across the nanowire, with only minor deviations at the very ends, as shown in Fig.~\ref{Fig:swaveCurrentResponse}(a) (blue curve), with its bulk value approaching $4t/\pi$, the stiffness of a clean Hermitian superconductor~\cite{ScalapinoPRB1993}.
This bulk value is the kinetic energy per bond of the half-filled nanowire with hopping $t$. The phase stiffness can further be divided into two parts: $K_j=K_j^{\rm D}+K_j^{\rm P}$. The diamagnetic part $K_j^{\rm D}$ arises due to the explicit dependence of the Hamiltonian $\cH$ on the phase twist $\phi$, while the paramagnetic part $K_j^{\rm P}$ arises from the $\phi$ dependence of the eigenstates~\cite{ScalapinoPRB1993, supp}. 
In Fig.~\ref{Fig:swaveCurrentResponse}(a), we also show $K_j^{\rm D}$ (red) and $K_j^{\rm P}$ (green). 
We find that when $\Delta > \Delta_c$, the total phase stiffness $K_j \simeq K_j^{\rm D}$ and $K_j^{\rm P} \simeq0$ in the bulk. However, for $\Delta \ll \Delta_c$, $K_j^{\rm D} \simeq -K_j^{\rm P}$, such that the total phase stiffness $K_j\simeq0$, as in a Hermitian metal or insulator under OBC.

%~~~~~~~~~~~~~~~~~~~~~~~~~~~~~~~~~~~~~~~~~~~~~~~~~~~~~~~~~
% %~~~~~~~~~~~~~~~~~~~~~~~~~~~~~~~~~~~~~~~~~~~~~~~~~~~~~~~~~
% %~~~~~~~~~~~~~~~~~~~~~~~~~~~~~~~~~~~~~~~~~~~~~~~~~~~~~~~~~
% %~~~~~~~~~~~~~~~~~~~~~~~~~~~~~~~~~~~~~~~~~~~~~~~~~~~~~~~~~

The phase stiffness is exactly mirror symmetric, $K_j=K_{N-j}$, by the symmetry $\chi$ [see Fig.~\ref{Fig:swaveCurrentResponse}(a)]. We therefore characterize the nanowire by its bulk stiffness, $K\equiv K_{\lfloor N/2\rfloor}$. In Fig.~\ref{Fig:swaveCurrentResponse}(b), we show the bulk stiffness $K$ in the $\Delta \mhyphen \kappa$ plane. For small $\Delta$ and $\kappa$, $K\simeq0$ (white region), but $K$ becomes large, i.e., the nanowire becomes phase rigid as soon as $\Delta,\kappa$ exceed the crossover values $\Delta_c,\kappa_c$ (red curve). In Fig.~\ref{Fig:swaveCurrentResponse}(c), we then fix the diminishingly small $\Delta=10^{-5}$ and show $K$ as a function  of $\kappa$ for $N=200$ (solid red) and $N=500$ (dashed blue), with vertical lines marking $\kappa_c(N,\Delta)$.  
As seen, phase stiffness switches on sharply at the crossover $\kappa\simeq\kappa_c$, thus earlier for the longer wire, and directly approaches $4t/\pi$ (dotted orange), the stiffness of a Hermitian superconductor.  %The inset illustrates how this sharp onset of phase rigidity occurs in progressively shorter wires, with $N_c$ quickly decreasing as a function of the non-reciprocity $\kappa$ from the Hermitian limit of the coherence length (dotted lines).
Thus, the crossover scales $\kappa_c$, or equivalently $N_c, \Delta_c$, all defined through Eq.~\eqref{Eq:CriticalDelta} by the opening of the point gap, also set the scales at which the 1D nanowire becomes phase rigid. This establishes global phase rigidity from the cNHSE.

{\it Pairing versus level spacing.---}
To further understand the dramatic effect of the cNHSE on superconductivity,  
we draw an analogy with Anderson's criterion, which states that self-consistent pairing is lost in a small superconducting grain when the level spacing exceeds the bulk gap~\cite{AndersonJPCS1959}. Although in a proximitized 1D nanowire as considered here, the pairing gap itself is imposed and does not vanish, the same criterion determines when the nanowire becomes phase-rigid and hence truly superconducting. In a Hermitian nanowire ($\kappa=0$), uniform pairing couples each electron level $\varepsilon_m$ only to a hole level with the same wavefunction, which lies at $-\varepsilon_m$ (see SM~\cite{supp}). For even $N$, these two levels are separated by at least $\delta\varepsilon\simeq2\pi t/(N+1)$, so pairing mixes them appreciably only once $\Delta$ is comparable to $\delta\varepsilon$. The natural control parameter for superconductivity is therefore $\Delta/\delta\varepsilon=(N+1)/(\pi\xi)$, where $\xi=2t/\Delta$ is the superconducting coherence length in the wire, defining the natural length scale.
However, in the NH nanowire, the factors $e^{\pm2\eta j}$ of Eq.~\eqref{Eq:Similarity} make pairing non-uniform, and we find that it can now couple the degenerate electron and hole levels of the transformed nanowire $\tilde{\cH}_0$ with strength $\Delta_{\rm eff}=(\Delta/\Delta_c)\,\tilde t/(N+1)$ at the Fermi level for $\Delta\ll\Delta_c$ (see SM~\cite{supp}). This coupling
then reorganizes the spectrum once it is comparable to the level spacing $\delta\varepsilon'=2\pi\tilde t/(N+1)$. 
Thus, in the NH case, a new control parameter can be defined as $\Delta_{\rm eff}/\delta\varepsilon'=(\Delta/\Delta_c)/2\pi$. \footnote{
$\Delta_{\rm eff}$ is technically derived only for $\Delta \ll \Delta_c$, but the control parameter $\Delta_{\rm eff}/\delta\varepsilon'=(\Delta/\Delta_c)/2\pi$ is valid beyond the crossover scale as supported by the data collapse in Fig.~\ref{Fig:swaveCurrentResponse}(d).}

In Fig.~\ref{Fig:swaveCurrentResponse}(d), we show the bulk stiffness of the nanowire as a function of the control parameter $\Delta_{\rm eff}/\delta\varepsilon'$ for different lengths $N$ for the NH nanowire, while the inset shows the same behavior for a Hermitian nanowire as a function of $\Delta/\delta\varepsilon$. In both cases, the data for all $N$ collapse onto a single curve, showing that the stiffness depends on $N$ and $\Delta$ only via these control parameters. The stiffness saturates to the clean Hermitian bulk value (dotted orange lines) once $\Delta_{\rm eff} \simeq \delta \varepsilon'$ and $\Delta \simeq \delta \varepsilon$ in the NH and Hermitian cases, respectively (vertical dashed lines). 
Below saturation,%the threshold, 
$K$ grows quadratically in both cases, since for even $N$ no level lies at the Fermi energy, and the response to the twist starts at second order in the pairing. For odd $N$, there are degenerate energy levels at the Fermi energy, and they split at first order in $\Delta$, and thus, $K$ grows linearly instead, but still into analogously collapsed curves (see SM~\cite{supp}). 
%Thus, both the Hermitian and NH nanowires follow the same criterion: the phase stiffness is set by the ratio of the pairing that couples the levels near the Fermi energy to their level spacing, but with $\Delta$ replaced by $\Delta_{\rm eff} \propto 1/N$ in the NH case. 

The crucial difference in phase stiffness between the Hermitian and NH cases is thus in the dependence of their control parameters on the nanowire length $N$. In the Hermitian case, the control parameter $\Delta/\delta\varepsilon$ grows linearly with $N$, and the stiffness saturates once $\Delta/\delta \varepsilon \simeq 1$, i.e., $N\simeq \pi\xi$. Thus, for the illustrated case of $\Delta=10^{-5}$, the Hermitian nanowire becomes phase rigid only for $N \gtrsim \pi \xi \simeq6 \times 10^5$ sites.
In stark contrast, in the NH case, the control parameter $\Delta_{\rm eff}/\delta\varepsilon'\propto \Delta/\Delta_c$, such that it grows exponentially with $N$ [Eq.~\eqref{Eq:CriticalDelta}], with stiffness then switching on at $N\simeq N_c$, which is logarithmic in $1/\Delta$. For the same $\Delta=10^{-5}$ and $\kappa=0.5$, we thus find phase stiffness already at $N_c \simeq20$. In the inset of Fig.~\ref{Fig:swaveCurrentResponse}(c), we illustrate how $N_c$ develops as a function of $\kappa$ for several small $\Delta$, with horizontal dashed lines representing the coherence length in the Hermitian limit. As seen, finite non-reciprocity reduces the length required for a proximitized nanowire to become phase-rigid by many orders of magnitude.

%~~~~~~~~~~~~~~~~~~~~~~~~~~~~~~~~~~~~~~~~~~~~~~~~~~~~~~~~~
% %~~~~~~~~~~~~~~~~~~~~~~~~~~~~~~~~~~~~~~~~~~~~~~~~~~~~~~~~~
\begin{figure}
    \centering
    \includegraphics[width=0.49\textwidth]{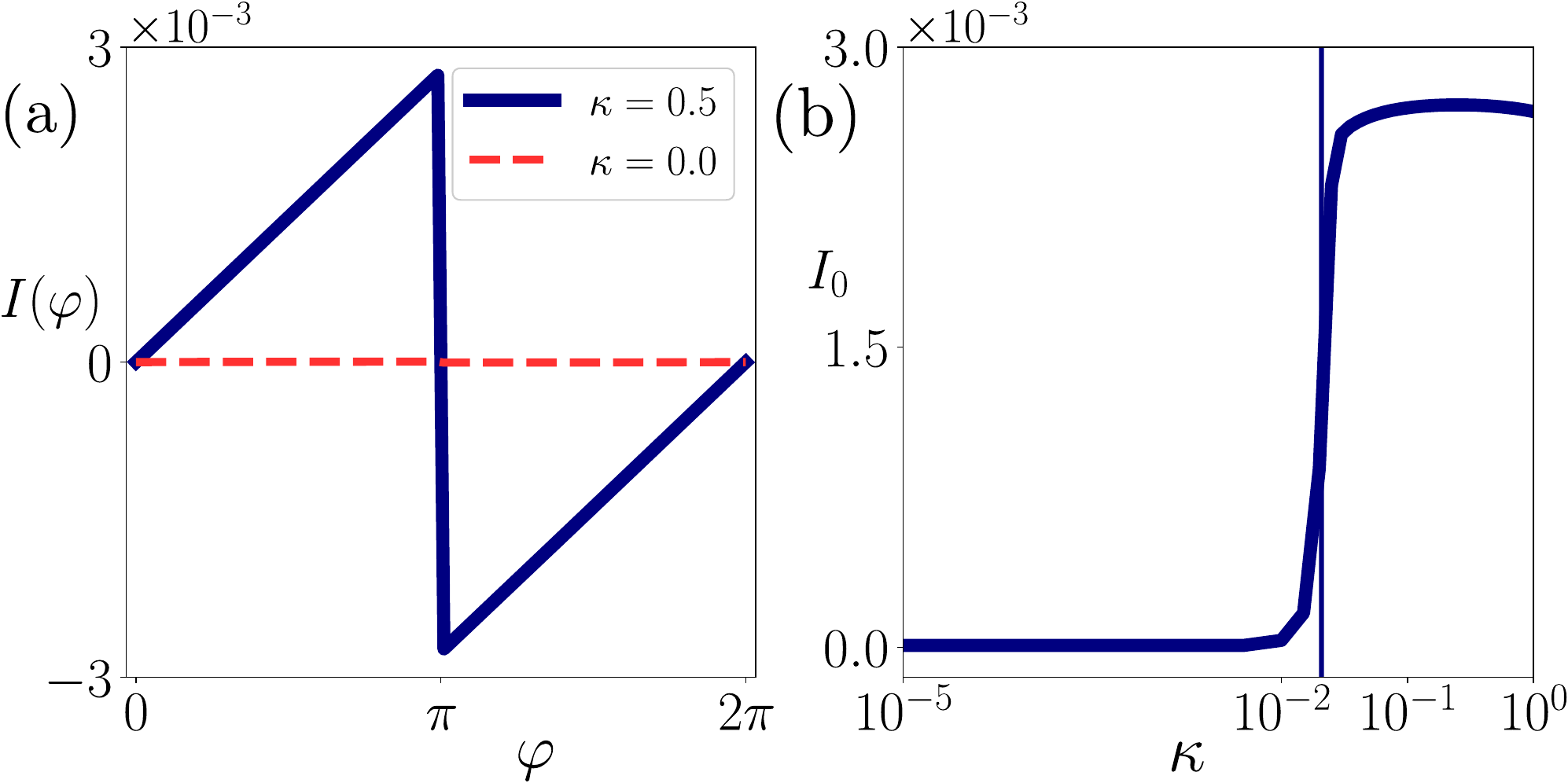}
    \caption{(a) Josephson current $I(\varphi)$ as a function of  phase bias $\varphi$ for $\kappa=0.5$ (solid blue) and $\kappa=0$ (dashed red). (b) Critical current $I_0$ as a function of $\kappa$, with vertical line marking $\kappa_c$. Here, $\Delta=10^{-5}$ and $N=200$.
    }
    \label{Fig:swaveJJ}
\end{figure}
% %~~~~~~~~~~~~~~~~~~~~~~~~~~~~~~~~~~~~~~~~~~~~~~~~~~~~~~~~~
% %~~~~~~~~~~~~~~~~~~~~~~~~~~~~~~~~~~~~~~~~~~~~~~~~~~~~~~~~~

{\it Josephson current.---}
Finally, we probe phase rigidity directly through the measurable Josephson current. To this end, we couple two NH superconductors with pairing phases $\pm \varphi/2$ through a normal site, acting as the tunneling barrier. We compute the Josephson current as $I(\varphi)={\rm Re}~\dd E_{\rm occ} (\varphi)/\dd \varphi $, with $E_{\rm occ} (\varphi)= \sum_{{\rm Re}(E_n) <0} E_n$~\cite{CayaoPRBL2024} and plot the result in Fig.~\ref{Fig:swaveJJ}(a) for $\kappa=0.5$ (blue) and $\kappa=0$ (red) for a $N=200$ nanowire. The current is linear in $\varphi$ with a jump at $\varphi=\pi$. However, for the chosen $\Delta=10^{-5}$, the nanowire length $N=200 \ll \xi \simeq10^5$ and the Hermitian junction can only carry a negligible current. In contrast, the large supercurrent through the NH junction is consistent with our finding of phase rigidity for much shorter lengths, $N \simeq N_c \simeq20$. In Fig.~\ref{Fig:swaveJJ}(b), we extract the critical current $I_0={\rm max_\varphi \lvert I(\varphi)\rvert}$ of the junction as a function of $\kappa$. In contrast to the supercurrent enhancement found by exceptional points in junctions coupled to reservoirs~\cite{CayaoPRB2024-2}, the large current here follows from the onset of phase rigidity in a nanowire longer than $N_c$. Indeed, we find that $I_0$ approaches a plateau at $\kappa_c$ (vertical line), i.e., once the nanowire becomes phase rigid, which occurs for a much smaller non-reciprocity $\kappa$ than at the exceptional points at $\kappa =\pm t$. The Josephson current thus offers a direct probe of the onset of phase rigidity.

{\it Conclusion and discussion.---}
In this work, we establish that a 1D nanowire with non-reciprocal hopping and proximity-induced conventional superconductivity realizes the cNHSE, with pairing naturally coupling the oppositely localized electron and hole skin modes. We find that a single crossover scale $\Delta_c(\kappa,N)$, in Eq.~\eqref{Eq:CriticalDelta}, or equivalently the length $N_c$, controls the point gap, edge-enhanced anomalous pair amplitude, bulk phase stiffness, and Josephson current. The scale originates from the exponentially non-uniform pairing in a transformed Hermitian nanowire, which couples the degenerate electron level localized at one end of the nanowire to a hole level at the other end, with $\Delta_{\rm eff} \propto \Delta/\Delta_c$, which increases exponentially with $N$ [Eq.~\eqref{Eq:CriticalDelta}]. As a consequence, $N_c$ replaces the coherence length $\xi$ of a Hermitian nanowire. Since $N_c$ only grows logarithmically with $1/\Delta$, non-reciprocity reduces the length needed for phase rigidity by many orders of magnitude for the weak pairing expected in proximity setups. Consistently, we find phase rigidity also for $p$-wave pairing (see SM~\cite{supp}). %, and it also persists when the pairing is induced self-consistently by a parent superconductor, see the SM~\cite{supp}. 
The cNHSE thus controls not only the spectrum but also the defining property of a superconductor.

Our mechanism for phase rigidity in short nanowires requires only a simple ingredient: opposite skin effects of electrons and holes, which are guaranteed by the BdG structure of the Hamiltonian for spin-independent, non-reciprocal hopping. Such non-reciprocal couplings and the NHSE have been realized in various setups, including ultracold atomic gases~\cite{GouPRL2020, LiangPRL2022, ZhaoNature2025}, electrical circuits~\cite{HelbigNP2020}, photonic systems~\cite{XiaoNP2020, WeidemannScience2020}, mechanical systems~\cite{GhatakPNAS2020}, quantum processors~\cite{ShenNC2025}, and quantum Hall devices~\cite{OchkanNP2024}. Among these, our setup is particularly well-suited for current quantum simulators~\cite{ZhaoNature2025, ShenNC2025}, as it requires far fewer sites than its Hermitian counterpart ($N \approx 20$ instead of $\sim 10^5$ for $\Delta=10^{-5}$). In summary, our results establish that non-reciprocity can be exploited as a resource for quantum phase coherence: it makes nanowires that are orders of magnitude shorter than the superconducting coherence length phase rigid and capable of carrying a supercurrent.

%--------------------------------------------
%\noi \textbf{Model}
%--------------------------------------------

% \vspace{5mm} 
% \noi \textbf{\large Acknowledgments}
{\it Acknowledgments.---}
We acknowledge K.-E. Huhtinen and R. Arouca for helpful discussions. We acknowledge financial support from the Knut and Alice Wallenberg Foundation, Wallenberg Scholar program, KAW 2023.0244. Part of the computations were enabled by resources provided by the National Academic Infrastructure for Supercomputing in Sweden (NAISS), partially funded by the Swedish Research Council through grant agreement No.~2022-06725. 
In preparation of this manuscript, we have used assistance from OpenAI GPT-6 Astra and Anthropic Claude Opus 5.5. We have checked and verified all the analyses and take full responsibility for the results.

% \vspace{5mm}
%\noi \textbf{\large Author contributions}

%\noi A.K.G. and A.M.B.-S. together designed the research. A.K.G. performed all the numerical and analytical calculations and analyzed the results. Both authors contributed to analyzing the final results. A.K.G. wrote the first draft and both authors contributed to the writing of the paper. A.M.B.-S. acquired the necessary funding and supervised the project.

% \vspace{5mm}
% \noi \textbf{\large Competing interests}

% \noi The authors declare no competing interests.

% \vspace{5mm}
% \noi \textbf{Correspondence} and requests for materials should be addressed to Arnob Kumar Ghosh.

\bibliographystyle{apsrev4-2mod}
\bibliography{bibfile.bib}

%============End of MAIN PAPER=============

%==============SUPPLEMENT=============
\clearpage
\newpage

\begin{onecolumngrid}
\begin{center}
	{\fontsize{12}{12}\selectfont
		\textbf{Supplemental Material for ``Phase-rigid superconductivity in short nanowires due to non-Hermitian skin effect''\\[5mm]}}
	{\normalsize Arnob Kumar Ghosh\,\orcidlink{0000-0003-0990-8341},  {Annica M. Black-Schaffer}\,\orcidlink{0000-0002-4726-5247}   \\[1mm]}
	{\small \textit{Department of Physics and Astronomy, Uppsala University, Box 524, 75120 Uppsala, Sweden}\\[0.5mm]}
\end{center}

\vspace{-0.1cm}
\normalsize
\begin{center}
    \parbox{16cm}{In this Supplemental Material, we provide additional derivations and results supporting the results in the main text. We first discuss the non-reciprocal nanowire without superconducting pairing in Sec.~\ref{Sec:Deltazero}. In Sec.~\ref{Sec:DeltaNonzero}, we first solve exactly the nanowire with pairing included and then analytically derive the crossover scale of the point gap for small pairing. Section~\ref{Sec:AnomalousGreenFunction} is devoted to the details of the anomalous Green's function and its behavior at large pairing. In Sec.~\ref{Sec:PhaseStiffness}, we study the site-resolved phase stiffness and define its diamagnetic and paramagnetic parts, and also show the bulk phase stiffness for odd $N$. In Sec.~\ref{Sec:LevelSpacing}, we compare the pairing with the level spacing for Hermitian and non-Hermitian nanowires. In Sec.~\ref{Sec:ProximitySC}, we compute the induced pairing and the phase stiffness when the pairing is obtained self-consistently from a parent superconductor. Finally, in Sec.~\ref{Sec:p-waveSC}, we extend our analysis to spinless $p$-wave pairing.
    } 
\end{center}
\newcounter{defcounter}
\setcounter{defcounter}{0}
\setcounter{equation}{0}
\renewcommand{\theequation}{S\arabic{equation}}
\setcounter{figure}{0}
\renewcommand{\thefigure}{S\arabic{figure}}
\setcounter{page}{1}
\pagenumbering{roman}
\setcounter{section}{0}
\renewcommand{\thesection}{S\Roman{section}}

%\tableofcontents

%-------------------------
\section{Non-reciprocal nanowire without superconducting pairing} \label{Sec:Deltazero}
%-------------------------
In this section, we discuss the eigenstates and eigenvalues of a 1D metallic nanowire with non-reciprocal hopping under open boundary conditions~(OBC). This section thus lays the foundation for then adding superconducting pairing to the system. We thus set $\Delta=0$ in Eq.~(1) in the main text. As a result, we have $\cH=h_e \oplus h_h $, with $h_e$ and $h_h$ denoting the decoupled Hamiltonians of electrons and holes, respectively, in a BdG formalism, which explicitly read
\begin{align}
    h_e=\begin{pmatrix}0&t_s&&\\ t_w&0&\ddots&\\ &\ddots&\ddots&t_s\\ &&t_w&0\end{pmatrix},\qquad
  h_h=-h_e^T=\begin{pmatrix}0&-t_w&&\\ -t_s&0&\ddots&\\ &\ddots&\ddots&-t_w\\ &&-t_s&0\end{pmatrix},
  \label{eq:hehh}
\end{align}
with $t_s=t+\kappa$ and $t_w=t-\kappa$. Here, $h_e$ represents a Hatano-Nelson chain with electron hopping strengths to the right and left, $t_s$ and $t_w$, respectively~\cite{HatanoPRL1996}. In $h_h$, the directions of the hoppings are reversed compared to $h_e$, as shown schematically in Fig.~1 in the main text. 

The eigenvalue equations for electrons and holes: $h_e\psi^e=E\psi^e$ and $h_h\psi^h=E\psi^h$, which can be solved with the Ansatz $\psi_j=c_1\beta^j_{1}+c_2 \beta_2^j$, where $\beta_{1,2}$ are the roots of $E=t_s \beta +t_w/\beta$ for electrons and $E=-t_w \beta -t_s/\beta$ for holes~\cite{YokomizoPTEP2020}. Under OBC for an $N$-site nanowire, we have the boundary conditions: $\psi_0^{e,h}=\psi_{N+1}^{e,h}=0$, as there are no sites at $j=0,N+1$. The boundary conditions give $c_2=-c_1$ and $(\beta_1/\beta_2)^{N+1}=1$. The product of the roots is $\beta_1 \beta_2=t_w/t_s$ for electrons and $t_s/t_w$ for holes, which, with the definition $e^{2 \eta}=t_s/t_w$ introduced in the main text, gives $\beta_{1,2}=e^{-\eta \pm i q_m}$ for electrons and $\beta_{1,2}=e^{\eta \pm i q_m}$ for holes, with $q_m=\frac{m \pi}{N+1}$ and $m=1,\cdots,N$. Thus, we obtain the following solutions:
\begin{align}
    \psi^e_m(j)&=e^{-\eta j} u_m(j), & E_m^e&= \varepsilon_m && \text{(electrons)}, \non \\ \psi^h_m(j)&=e^{\eta j} u_m(j), & E_m^h&=- \varepsilon_m && \text{(holes)},
    \label{Eq:Delta0states}
\end{align}
where $u_m(j)=\sqrt{\frac{2}{N+1}}\sin(q_mj)$ and $\varepsilon_m=2 \tilde{t} \cos q_m$, with $\tilde{t}=\sqrt{t_st_w}=\sqrt{t^2-\kappa^2}$.  In the Hermitian limit, $\kappa=0$, and thus $\eta=0$, we recover the standing-wave solutions $u_m$ of a finite-length 1D metallic wire, which satisfy the orthonormality and completeness relations: $\sum_{j}u_m(j)u_n(j)=\delta_{mn}$ and $\sum_{m}u_m(j)u_m(j')=\delta_{jj'}$, and where $q_m$ becomes the quasimomentum if periodic boundary conditions are invoked instead.
However, when the system is non-Hermitian with $\kappa \neq 0$, i.e., $\eta\neq0$, the eigenvectors $\psi^{e,h}_m$ are no longer orthogonal, rather, they are biorthonormal with the left eigenvectors, such that $\sum _j\bar{\psi}^{e,h}_m(j)\psi_n^{e,h}(j)=\delta_{mn}$ and $\sum _m\bar{\psi}^{e,h}_m(j)\psi_m^{e,h}(j')=\delta_{jj'}$, where $\bar{\psi}^{e}_m(j)=e^{\eta j} u_m(j)$ and $\bar{\psi}^{h}_m(j)=e^{-\eta j} u_m(j)$ are the left eigenstates of $h_{e}$ and $h_h$, respectively, satisfying $\bar{\psi}^T h=E\bar{\psi}^T$. From Eq.~\eqref{Eq:Delta0states}, we further find that the eigenstates of electrons and holes are now localized on the left and right ends of the system, respectively, with localization length $1/\eta$ for $\eta>0$, as schematically shown in Fig.~1 in the main text. The eigenvalues, however, still remain real for $\Delta=0$ even in the NH case, but with a modified bandwidth of $4\tilde{t}$, rather than $4t$ in the Hermitian case. Moreover, as $q_{N+1-m}=\pi -q_m$, we have $\varepsilon_{N+1-m}=-\varepsilon_m$, such that $E^h_{N+1-m}=E_m^e$, i.e., the electron level $m$ and hole level $N+1-m$ have the same energy. Thus, at $\Delta=0$, the eigenvalues of $\cH$ are two-fold degenerate with electron and hole eigenstates, which, for $\kappa\neq0$, are oppositely localized in the nanowire.

The factors $e^{\mp \eta j}$ in Eq.~\eqref{Eq:Delta0states} are the electron and hole entries of the similarity transformation $\mathcal{S}$ defined in the main text. As discussed in the main text, the transformation $\mathcal{S}$ maps $\cH$ onto a Hermitian Hamiltonian, $\tilde{\cH}_0=\tilde{h}_0\oplus(-\tilde{h}_0)$ with the same eigenvalues. Here, $\tilde{h}_0$ represents a Hermitian nanowire with hopping $\tilde{t}$, satisfying  $\tilde{h}_0u_m=\varepsilon_mu_m$. The skin profile factors $e^{\mp \eta j}$ are now instead contained in $\mathcal{S}$. Thus, although the similarity transformation $\mathcal{S}$ maps the NH Hamiltonian $\cH$ onto a Hermitian Hamiltonian $\tilde{\cH}_0$, the system remains NH because $\mathcal{S}$ is not unitary, with the skin profiles contained in the transformation $\mathcal{S}$.

%-------------------------
\section{Non-reciprocal nanowire with pairing: Point gap and crossover scale} \label{Sec:DeltaNonzero}
%-------------------------
In this section, we introduce a finite superconducting pairing $\Delta$ to the results in Sec.~\ref{Sec:Deltazero}, which couples the oppositely localized electron and hole skin modes, to establish the opening of a point gap in the spectrum and thereby also derive the crossover scale $\Delta_c$.

%......................................
\subsection{Exact solution}\label{SubSec:ExactDelta}
%......................................

For $\Delta \neq 0$, the pairing term couples $h_e$ and $h_h$ of Eq.~\eqref{eq:hehh}, such that $\cH$ reads
\begin{align}
    \cH = \begin{pmatrix}
        h_e &  \Delta \mathbb{I} \\
        \Delta \mathbb{I} & h_h
    \end{pmatrix},
    \label{Eq:HamSupp}
\end{align}
where $\mathbb{I}$ is an $N\times N$ identity matrix. Due to the lattice structure, the eigenvalue equation $\cH \vect{\psi} = E \vect{\psi}$ can be put in the form
\begin{align}
    E\vect{\psi}_j=
    \begin{pmatrix}
    t_s&0\\
    0&-t_w
    \end{pmatrix}\vect{\psi}_{j+1}
    +\begin{pmatrix}
    0&\Delta\\ 
    \Delta&0
    \end{pmatrix}\vect{\psi}_j
    +\begin{pmatrix}
    t_w & 0 \\ 
    0 & -t_s
    \end{pmatrix}\vect{\psi}_{j-1},
    \label{Eq:EigenvalueFullH}
\end{align}
where $\vect{\psi}_j=(\psi^e_j,\psi^h_j)^T$. For $\Delta=0$, Eq.~\eqref{Eq:EigenvalueFullH} becomes two decoupled equations, as discussed in Sec.~\ref{Sec:Deltazero}. We here use the Ansatz $\vect{\psi}_j=\beta^j\vect{v}$, where $\vect{v}=(v^e,v^h)^T$ is a constant two-component vector. Inserting this Ansatz into Eq.~\eqref{Eq:EigenvalueFullH}, we obtain
\begin{align}
    \cH(\beta)\vect{v}=E\vect{v}, \quad \text{with}~\cH(\beta)=
    \begin{pmatrix}
        h_e(\beta) &  \Delta \\
        \Delta & h_h(\beta)
    \end{pmatrix},
    \label{Eq:Hbeta}
\end{align}
where $h_e(\beta)=t_s \beta + t_w/\beta$ and $h_h(\beta)=-t_w \beta - t_s/\beta$. For a non-zero $\vect{v}$, we require $\det\left[ E-\cH(\beta)\right]=0$, which results in
\begin{align}
    &\det\left[ E-\cH(\beta)\right]=  \left[E-h_e(\beta)\right] \left[E-h_h(\beta)\right] - \Delta^2 = \left[E- \kappa (\beta-\beta^{-1}) \right]^2- t^2 (\beta+\beta^{-1})^2 -\Delta^2 = 0
    \label{Eq:nonZerosolCondition}.
\end{align}
For $\Delta=0$, Eq.~\eqref{Eq:nonZerosolCondition} factorizes into $E=h_e(\beta)$ and $E=h_h(\beta)$, such that we obtain the electron and hole roots of Eq.~\eqref{Eq:Delta0states} in Sec.~\ref{Sec:Deltazero}. Equation~\eqref{Eq:nonZerosolCondition} is a polynomial equation of fourth degree in $\beta$ (achieved when multiplied by $\beta^2$). Each root gives a solution $\vect{\psi}_j=\beta^j\vect{v}$ of Eq.~\eqref{Eq:EigenvalueFullH}, where $\beta$ is the factor by which it changes from one site to the next: $\vect{\psi}_{j+1}=\beta\vect{\psi}_j$. For $|\beta|<1$, the solution decays from the left end into the nanowire, while for $|\beta|>1$ it decays from the right end. For $\Delta=0$, the electron and hole skin modes of Sec.~\ref{Sec:Deltazero} have $|\beta|=e^{-\eta}<1$ and $|\beta|=e^{\eta}>1$, respectively. When $|\beta|=1$, we can represent it as $\beta=e^{ik}$, with $k$ being the Bloch wave vector, and the solution is an extended Bloch wave instead of a localized skin mode. Thus, $|\beta|$ indicates whether the system exhibits skin modes. In the literature, $\beta$ is utilized to define the generalized Brillouin zone~(GBZ)~\cite{YaoSPRL2018, YokomizoPRL2019} and the skin effect appears when the GBZ deviates from the unit circle $|\beta|=1$, which is the usual Brillouin zone of a Hermitian crystalline system. For a given $\beta$, Eq.~\eqref{Eq:nonZerosolCondition} gives the two energies
\begin{align}
    E_\pm(\beta)=\kappa\big(\beta-\beta^{-1}\big)\pm\sqrt{t^2\big(\beta+\beta^{-1}\big)^2+\Delta^2},
    \label{Eq:Ebeta}
\end{align}
which, for $\beta=e^{ik}$, become the two bands of the nanowire under periodic boundary conditions, $E^\infty(k)=2i\kappa\sin k\pm\sqrt{4t^2\cos^2k+\Delta^2}$ (as also discussed in the main text).

Now, as $\beta-\beta^{-1}$ and $(\beta+\beta^{-1})^2$ are unchanged by $\beta\to-1/\beta$, so is Eq.~\eqref{Eq:nonZerosolCondition}. Thus, the roots of Eq.~\eqref{Eq:nonZerosolCondition} come in pairs: $(\beta,-1/\beta)$. Since $|\beta|\cdot|{-1/\beta}|=1$, each pair has one root with $|\beta|\le1$ and one with $|\beta|\ge1$, i.e., one solution decays from the left end and the other from the right end. We label the roots with $|\beta|\le1$ by $\beta_{1,2}$ and their partners by $\beta_3=-1/\beta_2$ and $\beta_4=-1/\beta_1$, such that $|\beta_1|\le|\beta_2|\le1\le|\beta_3|\le|\beta_4|$. Next, we consider the trial solution of the form: $\vect{\psi}_j=\sum_{i=1}^{4} c_i \beta_i^j \vect{v}_i$, where $\vect{v}_i$ solves Eq.~\eqref{Eq:Hbeta} for $\beta=\beta_i$, with $\vect{v}_{1,2}=(d_{1,2},\Delta)^T$, $\vect{v}_{3,4}=(\Delta,d_{2,1})^T$, where $d_i=E-h_h(\beta_i)=E+t_w\beta_i + t_s /\beta_i$. We further impose OBC, such that we have the following conditions: $\vect{\psi}_0=\vect{\psi}_{N+1}=\vect{0}$, which gives four linear equations for the coefficients $c_i$: $\sum_i c_i \vect{v}_i= \vect{0}$ and $\sum_i c_i \beta_i^{N+1} \vect{v}_i=\vect{0}$. For a non-zero solution for $c_i$, we need the determinant $D$ of the matrix with columns $(\vect{v}_i,\beta_i^{N+1}\vect{v}_i)^T$ to vanish, such that
\begin{align}
    D= \det \begin{pmatrix}
        d_1 & d_2 & \Delta & \Delta \\
         \Delta &  \Delta & d_2 & d_1 \\
        d_1 \beta^{N+1}_1 & d_2\beta^{N+1}_2 & \Delta\beta^{N+1}_3 & \Delta\beta^{N+1}_4 \\
         \Delta\beta^{N+1}_1 & \Delta\beta^{N+1}_2 & d_2\beta^{N+1}_3 & d_1\beta^{N+1}_4
    \end{pmatrix}=0.
    \label{Eq:DetEqs-wave}
\end{align}
Defining $R=\Delta (d_1-d_2)/(d_1d_2 - \Delta^2)$, with $d_1d_2 \neq \Delta^2$, the condition $D=0$ reads
\begin{align}
    \left(\beta_2^{N+1} - \beta_1^{N+1}\right) \left(\beta_4^{N+1} - \beta_3^{N+1}\right) = R^2 \left(\beta_3^{N+1} - \beta_1^{N+1}\right) \left(\beta_4^{N+1} - \beta_2^{N+1}\right).
    \label{Eq:BetaEquationExact}
\end{align}
Here, $R$ is a dimensionless quantity, since $d_{1,2}$ and $\Delta$ are energies, and to leading order $R$ is proportional to $\Delta$. 
For $\Delta=0$, $R=0$ and Eq.~\eqref{Eq:BetaEquationExact} then gives $(\beta_1/\beta_2)^{N+1}=1$ or $(\beta_3/\beta_4)^{N+1}=1$, as in Sec.~\ref{Sec:Deltazero} for the electrons and holes. Thus, electron and hole roots are decoupled for $\Delta=0$, as expected. However, for $\Delta \neq 0$, $R\neq0$ couples the electron and hole roots, since each solution $\beta_i^j\vect{v}_i$ then has both electron and hole components. This coupling lifts the degeneracy of the electron level $m$ and the hole level $N+1-m$, which have the same energy at $\Delta=0$. Similarly, the left and right localized $\Delta=0$ solutions are coupled when $\Delta \neq 0$. As a result, the skin modes become delocalized as $\Delta$ increases, and the conventional (Hermitian) bulk-boundary correspondence is restored~\cite{ZhangCSPRB2021}. Equation~\eqref{Eq:BetaEquationExact} is exact for any $\Delta$ and can be solved numerically for the roots $\beta_i$, which together with Eq.~\eqref{Eq:Ebeta} give the spectrum of the proximity-induced superconducting nanowire under OBC. This agrees completely with the numerically extracted spectrum in 
%reproducing the spectrum of the system under OBC, when used together with Eq.~\eqref{Eq:Ebeta},
Fig.~2(a) in the main text. However, a simple form of $\beta_i$ and $E$ is cumbersome to establish due to the complicated form of Eqs.~\eqref{Eq:Ebeta} and \eqref{Eq:BetaEquationExact} for general $\Delta$. Thus, next in Sec.~\ref{SubSec:SmallDelta}, we expand the expressions in the limit of small pairing.

%......................................
\subsection{Small pairing and crossover scale} \label{SubSec:SmallDelta}
%......................................
In this subsection, we consider a small pairing to obtain an analytical expression for the energies and, thereby, the crossover scale for $\Delta$ above which the point gap becomes large. Since the point gap grows smoothly with $\Delta$, we can only obtain a crossover scale rather than a sharp transition point. Nevertheless, it accurately marks the onset of the large point gap. This is illustrated directly in Fig.~2(b) of the main text, where the point gap starts to grow decisively beyond the finite-size gap at the crossover non-reciprocity $\kappa_c$.

To obtain the crossover scale, we first identify from Eq.~\eqref{Eq:nonZerosolCondition} that $E-h_e(\beta)=\Delta^2/ \left[E-h_h(\beta) \right]$. Thus, the electron and hole roots $\beta$ at a given $E$ differ from the $\Delta=0$ roots only by a relative shift of order $\Delta^2$. As a consequence, we represent the `movement' of $E$ in the complex plane by promoting the `quasimomenta' $q$ that we obtained in Sec.~\ref{Sec:Deltazero} for $\Delta=0$ to a complex number, $q=\theta-i\delta$, with $\theta,\delta\in \mathbb{R}$, such that 
\begin{align}
    E=2 \tilde{t} \cos q=2 \tilde{t}(\cos \theta \cosh \delta + i \sin \theta \sinh \delta )
    \label{Eq:Ecomplexgeneral}
\end{align}
is a complex number. The roots $\beta_i$ of the previous subsection can then be represented as $\beta_{1,2}=e^{-\eta \mp i q}$ and $\beta_{3,4}=-e^{\eta \mp i q}$.

Next, we expand the expression $R$ in the small $\Delta$ limit. We define $w=(\beta+1/\beta)$, which gives $h_e(\beta) - h_h(\beta)=2tw$. Then, using Eq.~\eqref{Eq:nonZerosolCondition}, we obtain $d_i=2tw_i+ \Delta^2/d_i$, which for $\Delta \ll \kappa$ becomes $d_i \simeq 2tw_i$ up to relative corrections $\Delta^2/ \lvert 2t w_i\rvert^2$. Using these expressions, we obtain
\begin{align}
    R \simeq \frac{\Delta (w_1-w_2)}{2tw_1w_2}=\frac{i \Delta \tilde{t}}{2t \kappa} f(q),
    \label{Eq:approxR}
 \end{align}
where $f(q)=\kappa^2 \sin q/(\kappa^2 + \tilde{t}^2 \cos^2 q)$ and we have used the relations: $e^\eta+e^{-\eta}=2t/\tilde{t}$, $e^\eta-e^{-\eta}=2\kappa/\tilde{t}$, and $w_{1,2}=(2/\tilde{t})(t \cos q \pm i \kappa \sin q)$.

Now we insert the roots $\beta_i$, expressed with a complex $q$, in Eq.~\eqref{Eq:BetaEquationExact} and obtain
\begin{align}
    4 (-1)^{N+1} \sin^2 [  (N+1)q ]=-R^2 e^{2 \eta (N+1)} \left[ 1 - (-1)^{N+1} e^{-2\eta (N+1)} \right]^2,
    \label{Eq:RsqEq}
\end{align}
where we have used $\beta_2^{N+1}-\beta_1^{N+1}=2ie^{-\eta (N+1)}\sin[(N+1)q]$, $\beta_4^{N+1}-\beta_3^{N+1}=2i(-1)^{N+1}e^{\eta (N+1)}\sin[(N+1)q]$, $\beta_3^{N+1}-\beta_1^{N+1}=e^{-i(N+1)q}[(-1)^{N+1}e^{\eta (N+1)}-e^{-\eta (N+1)}]$, and $\beta_4^{N+1}-\beta_2^{N+1}=e^{i(N+1)q}[(-1)^{N+1}e^{\eta (N+1)}-e^{-\eta (N+1)}]$. Then taking a square root of Eq.~\eqref{Eq:RsqEq} and using the expression of $R$ from Eq.~\eqref{Eq:approxR}, we obtain
\begin{align}
    \sin [(N+1)q]&= \pm \frac{i^{N+1}}{2}  \frac{\Delta}{\Delta_c} f(q) \left[ 1 - (-1)^{N+1} e^{-2\eta (N+1)} \right], \rm{with} \label{Eq:Sinqequation} \\
    \Delta_c&=\frac{2t \kappa}{\tilde{t}e^{\eta (N+1)}}=\frac{2t\kappa}{t_s} e^{-\eta N}. \label{Eq:criDeltaSM}
\end{align}
Here, $\Delta_c$ is the crossover pairing introduced in the main text [Eq.~(3)], and $\Delta$ enters Eq.~\eqref{Eq:Sinqequation} only through the dimensionless quantity $\Delta/\Delta_c$. Below, we show that the point gap in the spectrum can only become large for $\Delta \gg \Delta_c$, as the energy levels near $E=0$ move away from the real axis by more than the level spacing only for $\Delta \gg \Delta_c$, thereby forming a point gap. Note that Eq.~\eqref{Eq:Sinqequation} fixes the exponential dependence $\Delta_c\propto e^{-\eta N}$, which is the most important part of $\Delta_c$, as this part decreases exponentially with $N$ and $\eta$. The pre-factor $2t \kappa/t_s$ also follows from Eq.~\eqref{Eq:Sinqequation}, up to a numerical factor of $\mathcal{O}(1)$, which is a convention.

%We choose it such that the pairing enters Eq.~\eqref{Eq:Sinqequation} as $\Delta/(2\Delta_c)$ times the weight $f(q)$, which is largest at the Fermi level, $f(\pi/2)=1$. Equivalently, $\Delta=\Delta_c$ is the pairing at which the electron-hole coupling at the Fermi level, $|R|=\Delta\tilde t/(2t\kappa)$ [Eq.~\eqref{Eq:approxR}], equals the attenuation $e^{-\eta(N+1)}$ of a $\Delta=0$ skin mode across the nanowire. With this choice, $\Delta_c$ locates the crossover directly. 

Next, we discuss the energies of the levels near the Fermi level and the resulting point gap. We first derive a general expression for even $N$, which holds for any $\Delta/\Delta_c$, and then discuss it in three limits: $\Delta \ll \Delta_c$, $\Delta \simeq \Delta_c$, and $\Delta \gg \Delta_c$. We discuss the case for odd $N$ at the end of this section. 

We consider a level near the Fermi level, set at $E=0$ as we consider half-filling in the main text. 
For $\Delta=0$, $E=2 \tilde{t} \cos q$ vanishes at $q=\pi/2$, which sets the Fermi momentum. For $\Delta \neq 0$ and small, we still have $q\simeq\pi/2$, such that $\sin q \simeq 1$ for these states close to the Fermi level. We then get $f(q)=\sin q/[1+E^2/(4 \kappa^2)] \simeq 1$ for $|E| \ll \kappa$.
Furthermore, for $\eta N \gg 1$, the last factor in brackets in Eq.~\eqref{Eq:Sinqequation} is $\simeq1$ and thus Eq.~\eqref{Eq:Sinqequation} takes, near the Fermi energy, the form 
\begin{align}
    \sin [(N+1)q]=\pm \frac{i^{N+1}}{2} \frac{\Delta}{\Delta_c}. 
    \label{Eq:SinEqFermiEnegy}
\end{align}
With $q=\theta - i \delta$, we have 
\begin{align}
    \sin[(N+1)q]=\sin[(N+1)\theta] \cosh [(N+1)\delta]-i \cos[(N+1) \theta] \sinh[(N+1)\delta],
    \label{Eq:Sinqcomplex}
\end{align}
and the energy $E=2 \tilde{t} \cos q$ likewise has the real and imaginary parts given in Eq.~\eqref{Eq:Ecomplexgeneral}, such that $|E|^2=4\tilde{t}^2 (\cos^2 \theta + \sinh^2 \delta)$. For even $N$, $i^{N+1}=\pm i$, and the right-hand side of Eq.~\eqref{Eq:SinEqFermiEnegy} is imaginary. Now, comparing the real parts of Eqs.~\eqref{Eq:SinEqFermiEnegy} and \eqref{Eq:Sinqcomplex} gives $\sin [(N+1) \theta]=0$, since $\cosh[(N+1)\delta] \geq 1$. Thus, $\theta =\theta_m = m \pi /(N+1)= q_m$, where we used the definition of $q_m$ from Sec.~\ref{Sec:Deltazero}. Hence, $\theta$ plays the role of $q_m$ in the $\Delta\neq0$ limit. Then, we have $\cos [(N+1)\theta]=(-1)^m$, and comparing the imaginary parts of Eqs.~\eqref{Eq:SinEqFermiEnegy} and \eqref{Eq:Sinqcomplex} gives
\begin{align}
    \sinh [(N+1) |\delta|] = \frac{\Delta}{2\Delta_c}.
    \label{Eq:SinConddelta}
\end{align}
Thus $\delta$ depends on $\Delta/\Delta_c$. 
Each pair of degenerate electron and hole levels near the Fermi level, and for small $\Delta$, thus keeps $\theta_m=q_m$ of Sec.~\ref{Sec:Deltazero} and additionally obtains $\delta= \pm |\delta|$, such that the energy spectrum is now given by
\begin{align}
    E^{\pm}_m= 2 \tilde{t} \left( \cos \theta_m  \cosh \delta \pm i \sin \theta_m \sinh |\delta|\right).
    \label{Eq:Epmthetadelta}
\end{align}
The pairing thus splits each degenerate pair into a complex-conjugate pair, with imaginary parts $\pm 2 \tilde{t} \sin \theta_m \sinh |\delta|$, which depend on $\Delta$ only through $\Delta/\Delta_c$ in Eq.~\eqref{Eq:SinConddelta}.

Now we can calculate the point gap, defined as $E_g= {\rm min}_n |E_n|$, i.e., the smallest distance of the OBC eigenvalues $E_n$ from the reference point $E=0$. Since all levels near $E=0$ have the same $|\delta|$ [Eq.~\eqref{Eq:SinConddelta}], $E_g$ is set by the levels with the smallest $|\cos \theta_m|$, i.e., $\theta_m=\pi/2 \pm \pi/ [2(N+1)]$, which also gives $|\cos \theta_m|=\sin \{ \pi/[2(N+1)] \}$. Thus, we obtain $E_g$ from $|E|$ as
\begin{align}
    E_g=2\tilde{t} \sqrt{ \sin^2 \left[ \frac{\pi}{2(N+1)} \right] + \sinh^2 \left[ \frac{1}{N+1} \sinh^{-1} \left( \frac{\Delta}{2\Delta_c}\right) \right]}.
    \label{Eq:PointGap}
\end{align}
The first term under the square root stems from the real parts of the energy levels and gives the finite-size gap $2\tilde{t} \sin \{ \pi/[2(N+1)] \}$ of the non-superconducting $\Delta=0$ levels, i.e., half the level spacing at $E=0$. The second term stems from their imaginary parts, which are due to the pairing and depend on $\Delta/\Delta_c$. Equations \eqref{Eq:SinEqFermiEnegy}-\eqref{Eq:PointGap} hold for any $\Delta/\Delta_c$, as long as $|E| \ll \kappa$ and $\eta N \gg 1$.

We now discuss the point gap in three limits, where we also use $N \gg 1$, such that the level spacing of the $\Delta=0$ levels at $\theta_m$ is $\delta \varepsilon'(\theta_m)\simeq2\pi \tilde{t} \sin \theta_m/(N+1)$, and the finite-size gap is $\pi \tilde{t}/(N+1)$.

%\tcr{At $\Delta=0$, Eq.~\eqref{Eq:Sinqequation} gives $\sin [(N+1)q]=0$, and we recover the real-valued solutions $q$ discussed in Sec.~\ref{Sec:Deltazero}. As we turn on $\Delta$, $q$ can become complex, which in turn makes $E$ complex [see Eq.~\eqref{Eq:Ecomplexgeneral}]. However, this effect is only dominant once $\Delta \gg \Delta_c$. Indeed, when $\Delta \ll \Delta_c$, the right-hand side of Eq.~\eqref{Eq:Sinqequation} becomes negligible, as $\lvert f(q) \rvert \le 1$ for real $q$, and as a result, $q$ remains close to the $q_m$ of the $\Delta=0$ solution. Next, we consider the case when $\Delta \gg \Delta_c$ at the Fermi energy, which lies at $E=0$, as we consider half-filling in the main text. For $\Delta=0$, the Fermi energy corresponds to $q=\pi/2$, where $E=2 \tilde{t} \cos q$ vanishes. When $\Delta \gg \Delta_c$, the modulus of the right-hand side of Eq.~\eqref{Eq:Sinqequation} exceeds one near the Fermi level, where $f(q\simeq\pi/2) \simeq 1$. Then $q$ becomes complex as the right-hand side of Eq.~\eqref{Eq:Sinqequation} is non-zero, and if $q$ is complex, then $E$ becomes complex as well.}

\textbf{$\bullet$ Case I $\mathbf{(\Delta \ll \Delta_c)}$:} From Eq.~\eqref{Eq:SinConddelta}, we in this case get $(N+1)|\delta| \simeq\Delta/(2\Delta_c) \ll 1$, such that $\cosh \delta \simeq 1$ and $\sinh |\delta| \simeq  |\delta| $. Then Eq.~\eqref{Eq:Epmthetadelta} becomes $E^\pm_m \simeq 2 \tilde{t} \cos \theta_m \pm i (\Delta/\Delta_c) \tilde{t} \sin \theta_m /(N+1)$. The imaginary parts thus grow linearly with $\Delta$ and are smaller than the level spacing $\delta \varepsilon'(\theta_m)$ by the factor $(\Delta/\Delta_c)/(2\pi) \ll 1$, such that the levels stay close to the real $\Delta=0$ levels. Furthermore, the second term in Eq.~\eqref{Eq:PointGap} is smaller than the first by the factor $[\Delta/(\pi \Delta_c)]^2 \ll 1$, such that $E_g \simeq\pi \tilde{t}/(N+1)$. Thus, the gap is close to the finite-size gap of the $\Delta=0$ levels and is not due to pairing, as also seen in Fig.~2(b) of the main text: the point gap $E_g$ remains nearly constant for $\kappa < \kappa_c$, i.e., as long as $\Delta < \Delta_c$.

\textbf{$\bullet$ Case II $\mathbf{(\Delta \simeq \Delta_c)}$:}
At similar $\Delta \simeq\Delta_c$, the right-hand side of Eq.~\eqref{Eq:SinEqFermiEnegy} is of order $1$, and so is $(N+1)|\delta|=\sinh^{-1}[\Delta/(2\Delta_c)]$ from Eq.~\eqref{Eq:SinConddelta}. Thus, $|\delta| \ll 1$ for $N \gg 1$, such that $\cosh \delta \simeq 1$ and $\sinh |\delta| \simeq |\delta|$, so that the imaginary parts in Eq.~\eqref{Eq:Epmthetadelta} are now $\pm [2 \tilde{t} \sin \theta_m/(N+1)] \sinh^{-1}[\Delta/(2\Delta_c)]$. However, the imaginary parts remain smaller than the level spacing as in the previous case, since $\sinh^{-1}[\Delta/(2\Delta_c)] < \pi$. As a consequence, Eq.~\eqref{Eq:PointGap} gives the point gap $E_g\simeq [2 \tilde{t}/(N+1)] \sqrt{(\pi/2)^2 + (\sinh^{-1}[\Delta/(2\Delta_c)])^2}$, which now starts to grow beyond the finite-size gap, but is still of the same order. Thus, $\Delta_c$ marks a crossover scale beyond which the point gap can outgrow the finite-size gap.

\textbf{$\bullet$ Case III $\mathbf{(\Delta \gg \Delta_c)}$:}
At $\Delta \gg \Delta_c$, the right-hand side of Eq.~\eqref{Eq:SinConddelta} becomes much larger than 1, which requires $(N+1) |\delta| \gg1$, where $\sinh [(N+1) |\delta|] \simeq e^{(N+1) |\delta|}/2$, such that $(N+1) |\delta| \simeq \ln (\Delta/\Delta_c)$. Thus, $(N+1) |\delta| $ grows logarithmically with $\Delta$. Since $\sinh |\delta| \geq |\delta|$, the imaginary parts in Eq.~\eqref{Eq:Epmthetadelta} are at least $\pm [2 \tilde{t} \sin \theta_m/(N+1)] \ln(\Delta/\Delta_c)$, and exceed the finite-size level spacing $\delta \varepsilon'(\theta_m)$ for $\ln(\Delta/\Delta_c) > \pi$. Thus, the levels near $E=0$ leave the real axis and lie above and below it. Away from the Fermi level, the right-hand side of Eq.~\eqref{Eq:Sinqequation} is reduced by $f(q)<1$, which vanishes for $q \to 0,\pi$, such that $|\delta|$ decreases toward the band edges, and the levels form a loop around $E=0$, and not a line gap with respect to the real axis, as shown in Fig.~2(a) in the main text. For $\ln(\Delta/\Delta_c) \ll N+1$, i.e., $|\delta| \ll 1$, Eq.~\eqref{Eq:PointGap} gives $E_g\simeq [2 \tilde{t}/(N+1)] \sqrt{(\pi/2)^2 + [\ln(\Delta/\Delta_c)]^2}$, such that $E_g\simeq [2 \tilde{t}/(N+1)] \ln(\Delta/\Delta_c)$ for $\ln(\Delta/\Delta_c) \gg \pi/2$. Thus, the point gap is set by the imaginary parts, i.e., by the loop around $E=0$, and grows with $\ln(\Delta/\Delta_c)$.

%~~~~~~~~~~~~~~~~~~~~~~~~~~~~~~~~~~~~~~~~~~~~~~~~~~~~~~~~~
% %~~~~~~~~~~~~~~~~~~~~~~~~~~~~~~~~~~~~~~~~~~~~~~~~~~~~~~~~~
\begin{figure}
    \centering
    \includegraphics[width=0.33\textwidth]{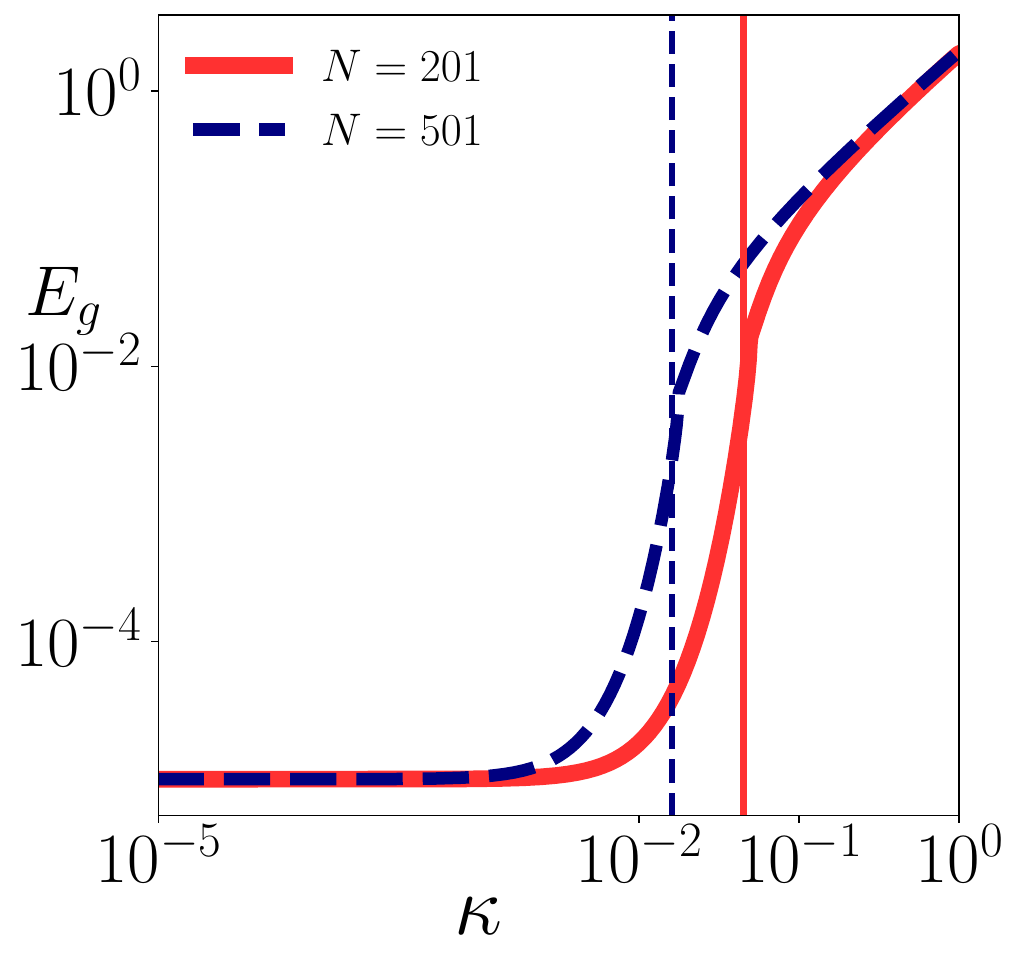}
    \caption{Point gap $E_g$ as a function of $\kappa$ for $N=201$ (solid red) and $N=501$ (dashed blue), with vertical lines marking $\kappa_c$. Remaining parameters are the same as in Fig.~2(b) in the main text.
    }
    \label{Fig:PointGapOdd}
\end{figure}
% %~~~~~~~~~~~~~~~~~~~~~~~~~~~~~~~~~~~~~~~~~~~~~~~~~~~~~~~~~
% %~~~~~~~~~~~~~~~~~~~~~~~~~~~~~~~~~~~~~~~~~~~~~~~~~~~~~~~~~

Finally, we discuss the case when $N$ is odd. For $\Delta =0$, the system has a degenerate pair of levels at $E=0$. In this case, $i^{N+1}= \pm 1$, and thus, the right-hand side of Eq.~\eqref{Eq:SinEqFermiEnegy} is real. Comparing the real and imaginary parts of Eqs.~\eqref{Eq:SinEqFermiEnegy} and \eqref{Eq:Sinqcomplex} gives two types of solutions, since the imaginary part of Eq.~\eqref{Eq:Sinqcomplex}, $\cos[(N+1)\theta] \sinh [(N+1) \delta]$, must vanish, which gives either $\delta=0$ or $\cos[(N+1)\theta]=0$. For the first solution $\delta=0$, the real part, $\sin [(N+1)\theta]=\pm \Delta/(2\Delta_c)$, has solutions only for $\Delta \le 2 \Delta_c$, since $|\sin [(N+1)\theta]| \le 1$. For the second solution $\cos[(N+1)\theta]=0$, $|\sin [(N+1)\theta]| = 1$, and the real part gives $\cosh[(N+1)|\delta|]=\Delta/(2\Delta_c)$, which has solutions only for $\Delta \ge 2 \Delta_c$, since $\cosh[(N+1)|\delta|] \ge 1$.

As a consequence, for $\Delta \leq 2 \Delta_c$, $\delta=0$ and $\sin[(N+1)\theta]=\pm \Delta/(2 \Delta_c)$, i.e., $\theta=q_m \pm \sin^{-1}[\Delta/(2 \Delta_c)]/(N+1)$. Each degenerate energy level at $q_m$ thus splits into two real levels, $E=2 \tilde{t} \cos \theta$. This includes the pair at $E=0$, for $m=(N+1)/2$, such that
\begin{align}
    E_g =2 \tilde{t} \  \sin\left[\frac{1}{N+1} \sin^{-1} \left(\frac{\Delta}{2 \Delta_c} \right) \right], \quad \Delta \leq 2 \Delta_c,
\end{align}
which vanishes for $\Delta \to 0$.
Thus, in the limit $\Delta \ll \Delta_c$, the levels stay real, unlike for even $N$, where they are instead complex-conjugate pairs. In this limit, the point gap is $E_g \simeq (\Delta/\Delta_c) \tilde{t}/(N+1)$.
At $\Delta=2\Delta_c$, neighboring levels meet at $\theta=(m+1/2)\pi/(N+1)$ at exceptional points, where $E_g=2 \tilde{t} \sin \{ \pi/[2(N+1)] \}$. 

For $\Delta \geq 2 \Delta_c$, the second solution applies: $\cos [(N+1) \theta]=0$ and $\cosh[(N+1)|\delta|]=\Delta/(2 \Delta_c)$, such that the levels become complex-conjugate pairs. Finally, in the limit $\Delta \gg \Delta_c$, we have $\cosh [(N+1) |\delta|] \simeq e^{(N+1)|\delta|}/2$, such that we obtain $(N+1) |\delta| \simeq \ln (\Delta/\Delta_c)$. Thus, we have the same condition for $\delta$ for odd $N$ as for even $N$, and the levels closest to $E=0$, at $\theta=\pi/2 \pm \pi /[2(N+1)]$, have the same real parts as for the even $N$. Taken together, for both even and odd $N$, the point gap becomes large compared to the level spacing only for $\Delta \gg \Delta_c$.

In Fig.~\ref{Fig:PointGapOdd}, we illustrate the point gap $E_g$ for odd $N$ as a function of $\kappa$. In contrast to the results for even $N$ in Fig.~2(b) of the main text, $E_g$ grows by orders of magnitude already for $\kappa < \kappa_c$, i.e., for $\Delta <\Delta_c$. The reason is that for odd $N$, the degenerate levels are at $E=0$ for $\Delta=0$ and they can then split along the real axis as soon as $\Delta \neq 0$, by a value $E_g \simeq (\Delta/\Delta_c) \tilde{t}/(N+1)$. For $\eta N \gg 1$, this splitting grows exponentially with $\eta N$, since $\Delta_c \propto e^{-\eta N}$. Despite $E_g$ increasing for $\kappa <\kappa_c$, the magnitude of $E_g$ remains small and almost the same as for even $N$ (compare the axis scale in both cases). As such, $\kappa_c$ still marks the onset of a large point gap for both even and odd $N$. Moreover, the onset of phase rigidity is also similar for even and odd $N$, as seen in Fig.~3(c) in the main text and in Fig.~\ref{Fig:PhaseStiffnessOddN} discussed below.

%Near the Fermi level, i.e., $E=0$, $f(q)\simeq1$ for $|E|\ll2\kappa$, and Eq.~\eqref{Eq:Sinqequation} can be solved in closed form for the levels closest to $E=0$. However, the parity of $N$ matters for $\Delta\lesssim\Delta_c$. For even $N$, the right-hand side of Eq.~\eqref{Eq:Sinqequation} is imaginary for real $q$, while the left-hand side is real.  The levels are therefore complex for any $\Delta>0$, but stay close to the real $\Delta=0$ levels for $\Delta\ll\Delta_c$. For odd $N$, both sides of Eq.~\eqref{Eq:Sinqequation} are real for real $q$. The levels closest to $E=0$ then stay real up to $\Delta\simeq2\Delta_c$, where they meet the neighboring levels at exceptional points and become complex-conjugate pairs. For $\Delta\gg\Delta_c$, both parities behave alike: near the Fermi level, $|\sin[(N+1)q]|\simeq e^{(N+1)\delta}/2$ for $(N+1)\delta\gg1$, so that $(N+1)\delta\simeq\ln(\Delta/\Delta_c)$. The levels near $E=0$ thus move away from the real axis, and the spectrum starts to form a loop around $E=0$, with a point gap that grows with $\ln(\Delta/\Delta_c)$.

%-------------------------
\section{Anomalous Green's function} \label{Sec:AnomalousGreenFunction}
%-------------------------

%~~~~~~~~~~~~~~~~~~~~~~~~~~~~~~~~~~~~~~~~~~~~~~~~~~~~~~~~~
% %~~~~~~~~~~~~~~~~~~~~~~~~~~~~~~~~~~~~~~~~~~~~~~~~~~~~~~~~~
\begin{figure}
    \centering
    \includegraphics[width=0.89\textwidth]{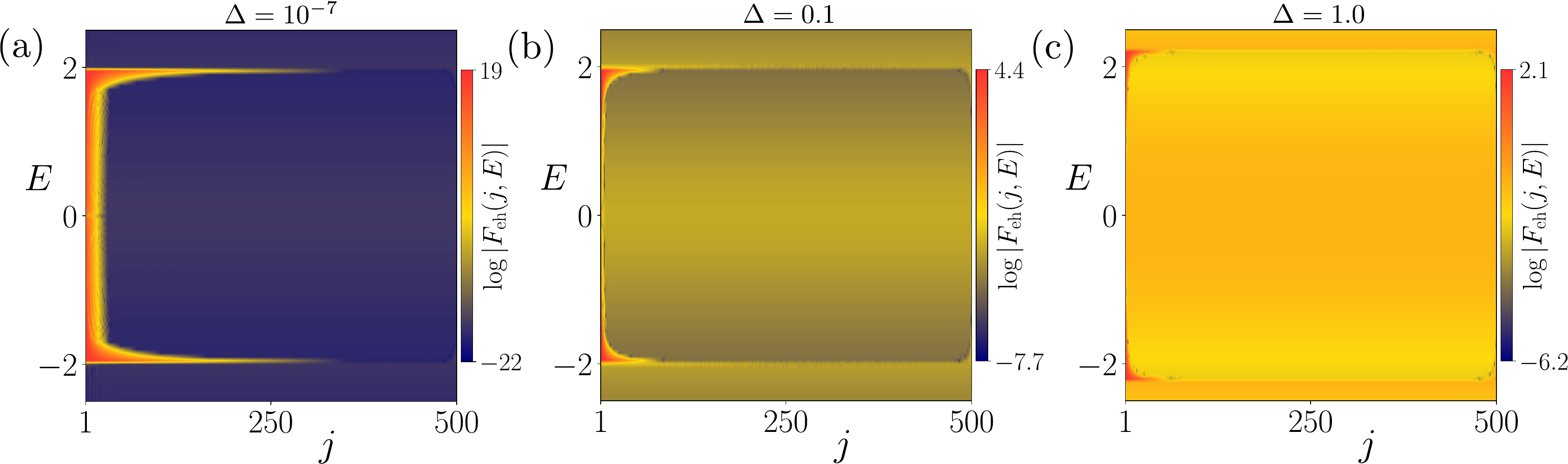}
    \caption{Pair amplitude, $\log \lvert F_{eh}(j,E) \rvert$ as a function of site index $j$ and energy $E$ for (a) $\Delta=10^{-7}$, (b) $\Delta=0.1$, and (c) $\Delta=1$. Remaining parameters are the same as in Fig.~2(c) in the main text. Note the large difference in maximum amplitudes indicated by the colorbars.
    }
    \label{Fig:pairamplitudes-wave}
\end{figure}
% %~~~~~~~~~~~~~~~~~~~~~~~~~~~~~~~~~~~~~~~~~~~~~~~~~~~~~~~~~
% %~~~~~~~~~~~~~~~~~~~~~~~~~~~~~~~~~~~~~~~~~~~~~~~~~~~~~~~~~

In this section, we discuss the dependence of the anomalous Green's function, or pair amplitude, on the superconducting pairing $\Delta$. As discussed in the main text, the similarity transformation $\mathcal{S}=\oplus_j e^{-\eta j \tau_z}$ gives 
\begin{align}
    \mathcal{S}^{-1} \cH \mathcal{S}=\tilde{\cH}=& \tilde{\cH}_0 + \tilde{\cH}_\Delta, \non \\
    =& \begin{pmatrix}
    \tilde{h}_0 & \vect{0}\\ 
    \vect{0}&-\tilde{h}_0
    \end{pmatrix}
    +\Delta \sum_j
    \begin{pmatrix}
    0&e^{2\eta j}\\ e^{-2\eta j}&0
    \end{pmatrix} \otimes \ket{j}\bra{j},
    \label{Eq:SimilarityofSM}
\end{align}
where $\vect{0}$ is an $N\times N$ null matrix. In the transformed pairing Hamiltonian $\tilde{\cH}_\Delta$, the hole-to-electron element is $(\tilde{\cH}_\Delta)_{(j,e),(j,h)}=\Delta e^{2\eta j}$ and the electron-to-hole element is $(\tilde{\cH}_\Delta)_{(j,h),(j,e)}=\Delta e^{-2\eta j}$. As $(z-\cH)^{-1}=\mathcal{S}(z-\tilde{\cH}_0-\tilde{\cH}_\Delta)^{-1}\mathcal{S}^{-1}$
and $\mathcal S$ is diagonal, we have the following relation
\begin{align}
  F_{eh}(j,z)=e^{-2\eta j}\tilde{F}_{eh}(j,z),\quad {\rm with} \quad \tilde{F}_{eh}(j,z)=\big[(z-\tilde{\cH}_0-\tilde{\cH}_\Delta)^{-1}\big]_{(j,e),(j,h)},
  \label{Eq:Fehgauge}
\end{align}
where $F_{eh}(j,z)=[(z-\cH)^{-1}]_{(j,e),(j,h)}$ is the local anomalous Green's function and $z=E+i\Gamma$. To continue, we define the electron and hole propagators for the Hermitian nanowire $\tilde{h}_0$ as $g^e=(z-\tilde{h}_0)^{-1}$ and $g^h=(z+\tilde{h}_0)^{-1}$, and represent $(z-\tilde{\cH}_0-\tilde{\cH}_\Delta)$ as
\begin{align}
    z-\tilde{\cH}_0-\tilde{\cH}_\Delta=\begin{pmatrix}
        (g^e)^{-1} & -D_+ \\
        -D_- & (g^h)^{-1}
    \end{pmatrix},
\end{align}
where $D_+={\rm diag}_j (\Delta e^{2 \eta j})$ converts a hole at site $j$ into an electron and $D_-={\rm diag}_j (\Delta e^{-2 \eta j})$ converts an electron into a hole. Inverting the block matrix, we obtain
\begin{align}
  \tilde{F}_{eh}(j,z)=\left[g^e\,D_+\tilde G^h\right]_{jj},\qquad{\rm with~} \tilde{G}^h=\left[(g^h)^{-1}-D_-g^eD_+\right]^{-1}.
  \label{Eq:Fblock}
\end{align}
Considering small $\Delta$, we expand $\tilde{G}^h$ to obtain the following series
\begin{align}
    \tilde{F}_{eh}(j,z)=\left[g^e D_+ g^h \right]_{jj}+\left[g^e D_+ g^h D_- g^e D_+ g^h\right]_{jj}+\cdots.
  \label{Eq:Dyson}
\end{align}
Each additional term contains one more pair of conversions, by $D_-$ at a site $j_2$ and by $D_+$ at a site $j_1$, with the factor $\Delta^2e^{2\eta(j_1-j_2)}\le\Delta^2e^{2\eta(N-1)}=(\Delta/\Delta_c)^2(2t\kappa/\tilde t)^2e^{-4\eta}$ [Eq.~\eqref{Eq:criDeltaSM}], so that small $\Delta$ here means $\Delta\ll\Delta_c$. To lowest order in $\Delta$ we only retain the first term of Eq.~\eqref{Eq:Dyson} and then obtain the anomalous Green's function $F_{eh}$ for the system [Eq.~\eqref{Eq:Fehgauge}] as
\begin{align}
   F_{eh}(j,z)=\Delta\sum_{j'=1}^N e^{2\eta(j'-j)} g^e_{jj'}(z) g^h_{j'j}(z)+\mathcal{O}(\Delta^3).
  \label{Eq:FehDyson}
\end{align}
As discussed in the main text, the exponential factor $e^{2\eta(j'-j)}$ in Eq.~\eqref{Eq:FehDyson} becomes largest, $e^{2 \eta (N-1)}$, when computed at the left end, $j=1$, and the pairing $\Delta$ supplied at the right end, $j'=N$, so that $F_{eh}$ is enhanced at the left end of the system. However, this sharp edge localization occurs only when $\Delta$ is small. In Fig.~\ref{Fig:pairamplitudes-wave}, we show $\lvert F_{eh}(j,E)\rvert$ with increasing $\Delta$ from panel (a) to (c). For a diminishingly small $\Delta$, the anomalous Green's function is strongly concentrated at the left edge, with its magnitude exceeding the bulk value by many orders of magnitude. However, as $\Delta$ increases in Figs.~\ref{Fig:pairamplitudes-wave}(b,c), the edge value decreases, and the bulk value grows, until $\lvert F_{eh}(j,E)\rvert$ becomes nearly uniform in the bulk, approaching the bulk value limit expected for a Hermitian system.

%-------------------------
\section{Phase stiffness: Diamagnetic and Paramagnetic contributions and result for odd \texorpdfstring{$N$}{N}} \label{Sec:PhaseStiffness}
%-------------------------
In the main text, we use the bond current $J_j$ to define the phase stiffness using the derivative as  $K_j=\dd J_j/\dd\phi|_{\phi\to0}$. 
The contribution to the total phase stiffness stems from two parts: $K_j=K_j^{\rm D}+K_j^{\rm P}$. The diamagnetic part $K_j^{\rm D}$ arises due to explicit $\phi$ dependence of the Hamiltonian $\cH$ at fixed eigenstates, which we can define as~\cite{ScalapinoPRB1993}
\begin{align}
    K_j^{\rm D}&=-{\rm Im} \sum_{{\rm Re} (E_n)<0} \left[\psi^{L\dagger}_{n,j}\,\tau_z \left(\partial_\phi T_+^{\phi} \right)\,\psi^R_{n,j+1}-\psi^{L\dagger}_{n,j+1}\,\tau_z\left(\partial_\phi T_-^{\phi} \right)\,\psi^R_{n,j}\right]_{\phi=0} \non \\
    &=-{\rm Re}  \sum_{{\rm Re} (E_n)<0} \left[\psi^{L\dagger}_{n,j}\,  T_+ \,\psi^R_{n,j+1}+\psi^{L\dagger}_{n,j+1}\, T_- \,\psi^R_{n,j}\right] \equiv - \mathcal{E}_j,
\end{align}
where in the second line, we used $\partial_\phi T_+^{\phi}|_{\phi=0}=iT_+\tau_z$, $\partial_\phi T_-^{\phi}|_{\phi=0}=-iT_-\tau_z$, and $\left[\tau_z,T_{\pm}\right]=0$. The diamagnetic part $K_j^{\rm D}$ is thus the negative of the bond energy $\mathcal{E}_j$ of the bond between sites $j$ and $j+1$. 
The paramagnetic part of the phase stiffness instead arises from the $\phi$ dependence of the eigenstates at fixed $T_\pm$ and reads as
\begin{align}
  K_j^{\rm P}=-{\rm Im}\!\!\sum_{{\rm Re}E_n<0}\!\!\Big[&\big(\partial_\phi\psi^{L\dagger}_{n,j}\big)\tau_zT_+\psi^R_{n,j+1}
    +\psi^{L\dagger}_{n,j}\tau_zT_+\big(\partial_\phi\psi^R_{n,j+1}\big)\non\\
   &-\big(\partial_\phi\psi^{L\dagger}_{n,j+1}\big)\tau_zT_-\psi^R_{n,j}-\psi^{L\dagger}_{n,j+1}\tau_zT_-\big(\partial_\phi\psi^R_{n,j}\big)\Big]_{\phi=0}.
  \label{eq:Kpara}
\end{align}
The paramagnetic part $K_j^{\rm P}$ can also be related to the static current-current correlation function of the Kubo formula~\cite{ScalapinoPRB1993}. For the chosen parameters in the main text, $\Delta \gg \Delta_c$ and thus $K^{\rm P} \simeq 0$.

%~~~~~~~~~~~~~~~~~~~~~~~~~~~~~~~~~~~~~~~~~~~~~~~~~~~~~~~~~
% %~~~~~~~~~~~~~~~~~~~~~~~~~~~~~~~~~~~~~~~~~~~~~~~~~~~~~~~~~
\begin{figure}
    \centering
    \includegraphics[width=0.33\textwidth]{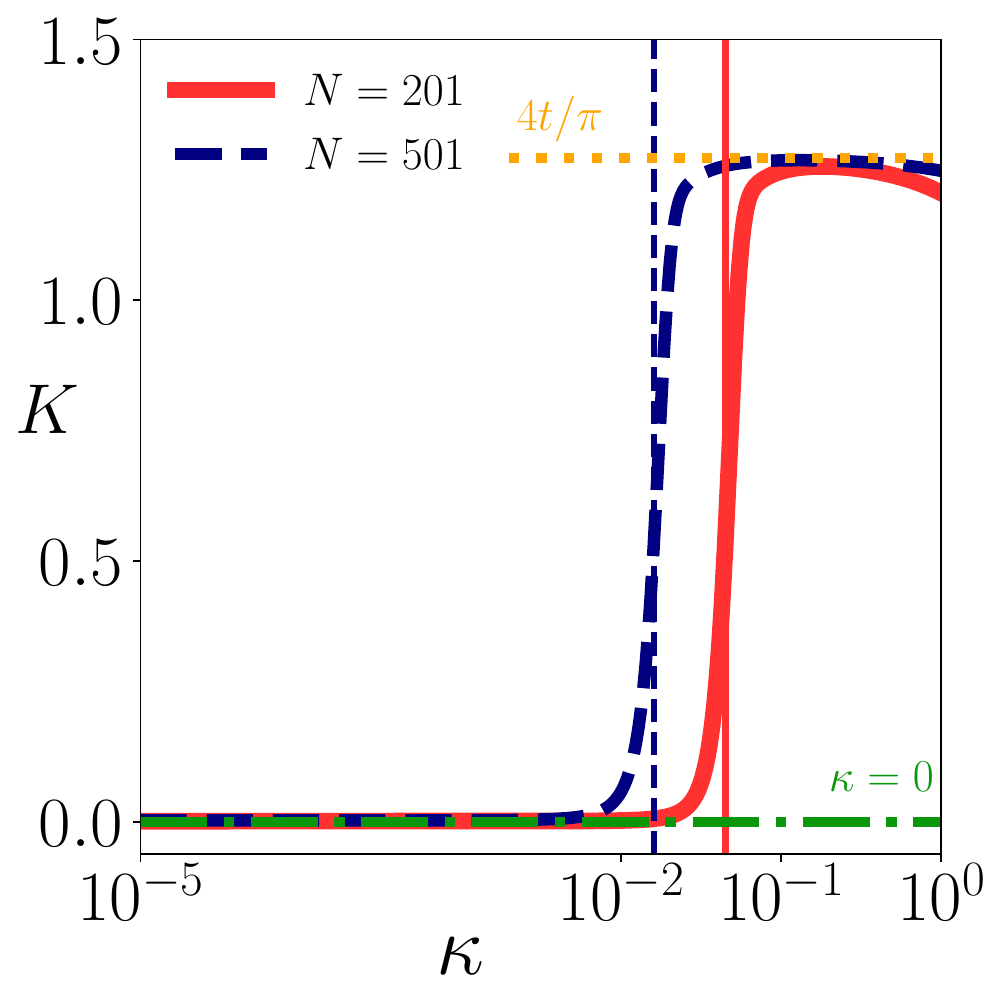}
    \caption{Bulk $K$ as a function of $\kappa$ for $\Delta=10^{-5}$ for $N=201$ (solid red) and $N=501$ (dashed blue), with vertical lines marking $\kappa_c$. Horizontal orange dotted and green dash-dotted lines represent $K$ for a bulk Hermitian superconductor and $\kappa=0$ short nanowire, respectively. All parameters are the same as in Fig.~3(c) in the main text, except the odd-$N$ nanowire lengths.
    }
    \label{Fig:PhaseStiffnessOddN}
\end{figure}
% %~~~~~~~~~~~~~~~~~~~~~~~~~~~~~~~~~~~~~~~~~~~~~~~~~~~~~~~~~
% %~~~~~~~~~~~~~~~~~~~~~~~~~~~~~~~~~~~~~~~~~~~~~~~~~~~~~~~~~

In Fig.~\ref{Fig:PhaseStiffnessOddN}, we show the bulk phase stiffness $K$ as a function of $\kappa$ for odd $N$: $N=201$ (red) and $N=501$ (blue), to complement the even $N$ results of the main text. The crossover $\kappa_c$ is marked by the vertical lines. Figure~\ref{Fig:PhaseStiffnessOddN} shows that odd-$N$ nanowires also become phase rigid as soon as $\kappa > \kappa_c$. This complements Fig.~3(c) of the main text.

%-------------------------
\section{Pairing versus level spacing} \label{Sec:LevelSpacing}
%-------------------------
In this section, we compare the pairing with the level spacing in the spectrum and obtain the control parameters governing the phase rigidity of the 1D nanowire in both the Hermitian and non-Hermitian cases.

%......................
\subsection{Hermitian nanowire}
%......................
For $\kappa=0$, we consider $h_0$ as the Hamiltonian for the 1D nanowire containing the hopping $t$, such that the full Hamiltonian in the presence of $s$-wave pairing reads
\begin{align}
    \cH= \begin{pmatrix}
        h_0 &  \Delta \mathbb{I} \\
        \Delta \mathbb{I} & -h_0
    \end{pmatrix}
    \label{Eq:HermitianH}.
\end{align}
We consider the basis made of standing waves $u_m$ of Sec.~\ref{Sec:Deltazero}: $\ket{e,m}=(u_m,0)^T$ and $\ket{h,m}=(0,u_m)^T$, with $u_m(j)=\sqrt{\frac{2}{N+1}}\sin(q_mj)$ and $q_m=m\pi/(N+1)$ and $m=1,2,\cdots N$. In this basis, $\cH$ is block-diagonal with the diagonal blocks $\varepsilon_m \tau_z + \Delta \tau_x$ and we can obtain the eigenvalues of $\cH$ as $E_{m,\pm}=\pm \sqrt{\varepsilon_m^2+\Delta^2}$, with $\varepsilon_m=2 t \cos q_m$. In this basis, we see that uniform pairing couples each electron at level $\varepsilon_m$ only to a hole level with the same wavefunction, which lies at $-\varepsilon_m$, see Fig.~\ref{Fig:PairingLevel}(a). Its coupling to all other hole levels $n\neq m$ vanishes by orthogonality: $\Delta \sum_j u_m(j)u_n(j)=0$. Near $E=0$, $q_m \simeq \pi /2$, so we can obtain the level spacing as $\delta \varepsilon=\varepsilon_m - \varepsilon_{m+1} \simeq 2 \pi t /(N+1)$. Therefore, pairing mixes/interchanges levels once $\Delta \simeq \delta \varepsilon$. Thus, we can define a control parameter for the Hermitian case as:
\begin{align}
    \frac{\Delta}{\delta \varepsilon}= \frac{(N+1)\Delta}{2\pi t} \simeq \frac{N}{\pi \xi},
    \label{Eq:ControlHermitian}
\end{align}
where $\xi=2t/ \Delta=v_{F}/\Delta$ is the superconducting coherence length, with $v_F=2t$ being the Fermi velocity. Thus, in a Hermitian system, the pairing becomes effective in a finite-size system once $N \gtrsim \pi \xi$~\cite{AndersonJPCS1959}. In the main text, we use $\Delta/\delta \varepsilon$ as the control parameter to study the data collapse behavior for the phase stiffness in the Hermitian nanowire. We find that when $\Delta/\delta \varepsilon \sim 1$, the nanowire becomes phase rigid for all $N$. 

In Fig.~\ref{Fig:PairingLevel}(a), we schematically show the pairing vs.~level spacing and energy splitting for the Hermitian nanowire. Note that for $m \neq N+1-m$, i.e., for every level if $N$ is even, the degenerate electron level $m$ and hole level $N+1-m$ are not coupled by $\Delta$ as they have orthogonal wavefunctions. Instead, the pair coupling is between electrons at energy $\varepsilon_m$ and holes at energy $-\varepsilon_m$, following the argument in the previous paragraph. 
However, for odd $N$, the electron level $m=(N+1)/2$, for which $N+1-m=m$, lies at $E=0$, so its degenerate hole level is also its pairing partner. Thus, any non-zero $\Delta$ couples them and splits them to $\pm \Delta$. This thus results in a splitting of the $E=0$ energy level by the full $\Delta$ at $E=0$, but, still, for $\Delta < \delta \varepsilon$ the pair-split levels lie inside the neighboring levels sitting at $\pm \delta \varepsilon$. In contrast, all other levels move only to $\pm\sqrt{\varepsilon_m^2+\Delta^2}$, i.e., by $\simeq\Delta^2/2|\varepsilon_m|\ll\Delta$, such that they mix appreciably only once $\Delta\gtrsim\delta\varepsilon$, even close to $E=0$. 
Thus, there is no notable level mixing for $\Delta < \delta \varepsilon$ in any case and thereby the same control parameter, Eq.~\eqref{Eq:ControlHermitian}, applies.

%~~~~~~~~~~~~~~~~~~~~~~~~~~~~~~~~~~~~~~~~~~~~~~~~~~~~~~~~~
% %~~~~~~~~~~~~~~~~~~~~~~~~~~~~~~~~~~~~~~~~~~~~~~~~~~~~~~~~~
\begin{figure}
    \centering
    \includegraphics[width=0.67\textwidth]{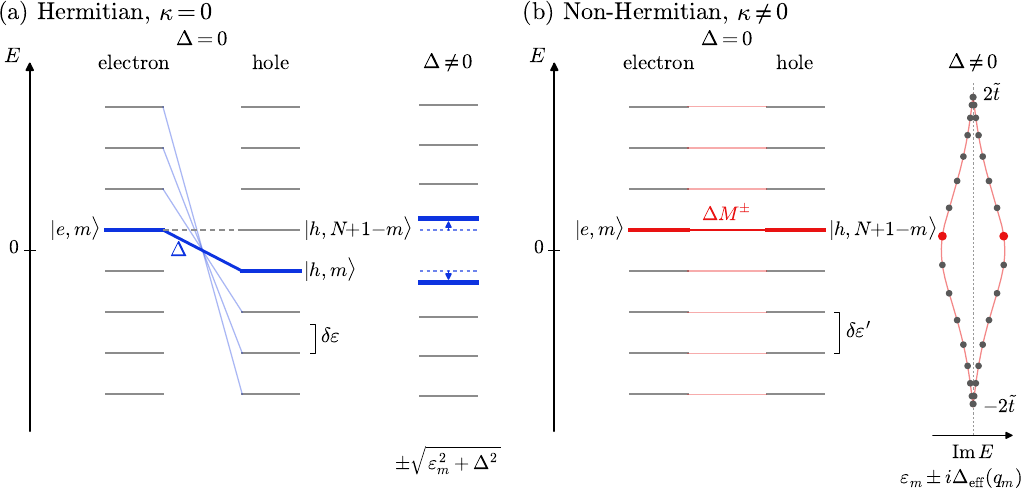}
    \caption{Schematic representation of pairing versus level spacing for even $N$ for (a) the Hermitian case and (b) the non-Hermitian case. In the Hermitian case, the pairing couples $\ket{e,m}$ at $\varepsilon_m$ to $\ket{h,m}$ at $-\varepsilon_m$, but not to the degenerate level $\ket{h,N+1-m}$. The pairing pushes the levels to $\pm \sqrt{\varepsilon_m^2+\Delta^2}$ (right panel). In the non-Hermitian case, the pairing can couple every degenerate pair with a matrix element $\Delta M^{\pm}$, which splits each pair off the real axis into $\varepsilon_m \pm i \Delta_{\rm eff}(q_m)$ (right panel).
    }
    \label{Fig:PairingLevel}
\end{figure}
% %~~~~~~~~~~~~~~~~~~~~~~~~~~~~~~~~~~~~~~~~~~~~~~~~~~~~~~~~~
% %~~~~~~~~~~~~~~~~~~~~~~~~~~~~~~~~~~~~~~~~~~~~~~~~~~~~~~~~~

%......................
\subsection{Non-Hermitian nanowire}
%......................
Here, we derive the NH equivalent of the control parameter, considering $\Delta \ll \Delta_c$.
For $\kappa \neq 0$, we utilize the similarity transformed Hamiltonian $\tilde{\cH}$ of Eq.~\eqref{Eq:SimilarityofSM}. Similar to the Hermitian case, we again consider the basis of the standing waves $u_m$, but now with energies $\varepsilon_m=2 \tilde{t} \cos q_m$ for $\ket{e,m}$ and $-\varepsilon_m$ for $\ket{h,m}$. The energies $\varepsilon_m$ remain real and at $\varepsilon_m=2 \tilde{t} \cos q$, the level spacing is $\delta \varepsilon'(q)\simeq  2 \pi \tilde{t}\sin q / (N+1)$. Around $E=0$, i.e.~$q\simeq \pi/2$, we obtain the level spacing  as $\delta \varepsilon' \simeq 2 \pi \tilde{t}/(N+1)$. Now, in this basis, the pairing has the elements
\begin{align}
    \braket{e,m|\tilde{\cH}_\Delta|h,n}=\Delta M_{mn}^+, \qquad \braket{h,n|\tilde{\cH}_\Delta|e,m}=\Delta M_{nm}^-,
\end{align}
where $M^{\pm}_{mn}=\sum_{j} e^{\pm 2 \eta j} u_m(j) u_n(j)$ with $M^{\pm}_{mn}=\delta_{mn}$ at $\eta=0$, i.e., in the Hermitian case. For degenerate pairs, i.e., electron level at $m$ and hole level at $N+1-m$, we denote $M^{\pm}=M^{\pm}_{m,N+1-m}$, which, using $u_{N+1-m}(j)=(-1)^{j+1}u_m(j)$, reads
\begin{align}
    M^{\pm}=\sum_{j=1}^{N} (-1)^{j+1} e^{\pm 2 \eta j} [u_m(j)]^2.
    \label{Eq:MpairNH}
\end{align}
In the Hermitian limit, i.e., $\eta=0$, the right-hand side of Eq.~\eqref{Eq:MpairNH} vanishes by the orthogonality of the two degenerate levels, such that pairing does not couple them, as discussed in the previous subsection. For both even and odd $N$, this holds for all levels except, for odd $N$, $m=(N+1)/2$ at $E=0$, which is its own partner. However, when $\eta \neq 0$, the weights $e^{\pm 2 \eta j}$ in Eq.~\eqref{Eq:MpairNH} prevent such a cancellation, and to first order in $\Delta$, the degenerate pair $\left\{ \ket{e,m}, \ket{h, N+1-m} \right\}$ splits into $E=\varepsilon_m \pm \Delta \sqrt{M^+ M^-}$.

To evaluate $M^\pm$, we first use $u_m(N+1-j)=(-1)^{m+1}u_m(j)$, while re-labeling $j \to N+1-j$ in Eq.~\eqref{Eq:MpairNH} gives $M^+=(-1)^{N+1}e^{2 \eta (N+1)}M^-$, such that $\sqrt{M^+M^-}= \pm i^{N+1} e^{\eta(N+1)}M^-$. Next, using $u_m(j)^2=[1-\cos (2q_mj)]/(N+1)$, we can represent $M^-$ as
\begin{align}
    M^-=\left[1+(-1)^Ne^{-2\eta(N+1)}\right] \frac{\tilde t^2\sin q_m f(q_m)}{2(N+1) t\kappa},
  \label{Eq:Mminus}
\end{align}
where $f(q)=\kappa^2 \sin q/(\kappa^2 + \tilde{t}^2 \cos^2 q)$ is the same function as defined in Sec.~\ref{SubSec:SmallDelta}. Then, we obtain the energy of the $m$th level in the presence of pairing $\Delta$ for $\Delta \ll \Delta_c$ as 
\begin{align}
    E_{m, \pm}=\varepsilon_m \pm i^{N+1} \Delta_{\rm eff}(q_m) \left[ 1 + (-1)^N e^{-2 \eta (N+1)} \right],
    \label{Eq:ENHspilit}
\end{align}
where we have defined $\Delta_{\rm eff}(q_m)$ as
\begin{align}
    \Delta_{\rm eff}(q)= \frac{\Delta}{\Delta_c} \frac{\tilde{t}\sin q f(q)}{N+1},
    \label{Eq:DeltaEff}
\end{align}
with $\Delta_c$ being defined in Eq.~\eqref{Eq:criDeltaSM}. Equation~\eqref{Eq:ENHspilit} shows how the energy levels split as we turn on $\Delta$, with $\Delta_{\rm eff}(q)$ acting as the effective pairing. Equations~\eqref{Eq:ENHspilit} and \eqref{Eq:DeltaEff} are valid for $\Delta \ll \Delta_c$ for both even and odd $N$: every degenerate pair is energy split, not only the levels within $\Delta$ of $E=0$. The parity of $N$ enters only through the product of the two pairing elements of the pair, $(\Delta M^+)(\Delta M^-)=\Delta^2M^+M^-$, with $M^+M^-=(-1)^{N+1}e^{2\eta(N+1)}(M^-)^2$ and $M^-$ real. For even $N$, this product is negative, and the pair splits off the real axis, $E_{m,\pm}\simeq\varepsilon_m\pm i\Delta_{\rm eff}(q_m)$ [see Fig.~\ref{Fig:PairingLevel}(b)]. For odd $N$, it is positive, as for two coupled levels of a Hermitian matrix, and the pair splits along the real axis, $E_{m,\pm}\simeq\varepsilon_m\pm\Delta_{\rm eff}(q_m)$; this includes the pair at $E=0$, for which $N+1-m=m$, and which splits into $E\simeq\pm(\Delta/\Delta_c)\,\tilde t/(N+1)$. In both cases, $\Delta_{\rm eff}$ measures how strongly the pairing mixes the pair.

Dividing Eq.~\eqref{Eq:DeltaEff} by $\delta\varepsilon'(q)$, we define the control parameter for the non-Hermitian case as
\begin{align}
  \frac{\Delta_{\rm eff}(q)}{\delta\varepsilon'(q)}=\frac{1}{2\pi}\frac{\Delta}{\Delta_c}\,f(q),
  \label{Eq:ControlNH}
\end{align}
which, at the Fermi level, where $f(\pi/2)=1$, is $(\Delta/\Delta_c)/2\pi$. Thus, $\Delta/\Delta_c$ plays the role of $\Delta/\delta\varepsilon$ of Eq.~\eqref{Eq:ControlHermitian} in the Hermitian case, and in the main text, we thus use 
\begin{align}
    \frac{\Delta_{\rm eff}(q=\pi/2)}{\delta\varepsilon'(q=\pi/2)} \equiv \frac{\Delta_{\rm eff}}{\delta\varepsilon'}=\frac{1}{2\pi} \frac{\Delta}{\Delta_c}
\end{align}
as the control parameter in the non-Hermitian case. 
Note that Eq.~\eqref{Eq:DeltaEff} assumes $\Delta \ll \Delta_c$. For $\Delta\gtrsim\Delta_c$, the levels reorganize into a loop in the complex plane around $E=0$, as shown in Fig.~2(a) in the main text. Still, based on our numerical results [see main text Fig.~3(d) for even $N$ and Fig.~\ref{Fig:DataCollapseOdd} for odd $N$], we can use the ratio in Eq.~\eqref{Eq:ControlNH} at the Fermi level ($q=\pi/2$) as a control parameter.
%and we use the ratio at the Fermi level only as a scaling variable, supported by the data collapse of $K$ [see main-text Fig.~3(d) for even $N$ and Fig.~\ref{Fig:DataCollapseOdd} for odd $N$]. 
Thus, the pairing becomes effective for $\Delta\gtrsim\Delta_c$, or equivalently when $N\gtrsim N_c$, since $\Delta/\Delta_c=e^{\eta(N-N_c)}$ with the crossover length $N_c$ defined in the main text%:
Notably, 
$\Delta_{\rm eff}$ grows as $e^{\eta N}/N$, while $\delta\varepsilon'$ decreases only as $1/N$, giving an exponential growth with $N$ in the NH case, or equivalently, $N_c$ is logarithmic in $1/\Delta$ in the NH case, in contrast to the linear in $\xi \sim 1/\Delta$ behavior in the Hermitian case.

%......................
\subsection{Data collapse for odd \texorpdfstring{$N$}{N}}
%......................
In the main text, we show the data collapse of the bulk phase stiffness $K$ for even $N$ as a function of the established control parameters in both the Hermitian and non-Hermitian cases. Here, we complement these results by showing that $K$ for different $N$ again collapses for odd $N$ in Fig.~\ref{Fig:DataCollapseOdd}, using the same control parameters. The main panel shows $K$ as a function of $\Delta_{\rm eff}/\delta \varepsilon'$ for a NH nanowire $\kappa\neq0$ and the inset shows the same but as a function of $\Delta/\delta \varepsilon$, for the corresponding Hermitian nanowire with $\kappa =0$. The only difference between the data collapse plot here and that in the main text is the functional form of the growth of $K$ with the control parameter. In the main text we find that $K$ grows quadratically with the control parameter before reaching a plateau when the control parameter reaches $1$. Here, for odd $N$, $K$ instead grows linearly with the control parameter. The linear growth in $K$ comes from the fact that there are two degenerate $E=0$ modes for odd $N$ and they split linearly into $\pm \Delta$ for $\kappa=0$ and $\pm (\Delta/\Delta_c)\tilde{t}/(N+1)$ for $\kappa \neq 0$. For both parities, $K$ saturates once the control parameter is close to 1.

%~~~~~~~~~~~~~~~~~~~~~~~~~~~~~~~~~~~~~~~~~~~~~~~~~~~~~~~~~
% %~~~~~~~~~~~~~~~~~~~~~~~~~~~~~~~~~~~~~~~~~~~~~~~~~~~~~~~~~
\begin{figure}
    \centering
    \includegraphics[width=0.32\textwidth]{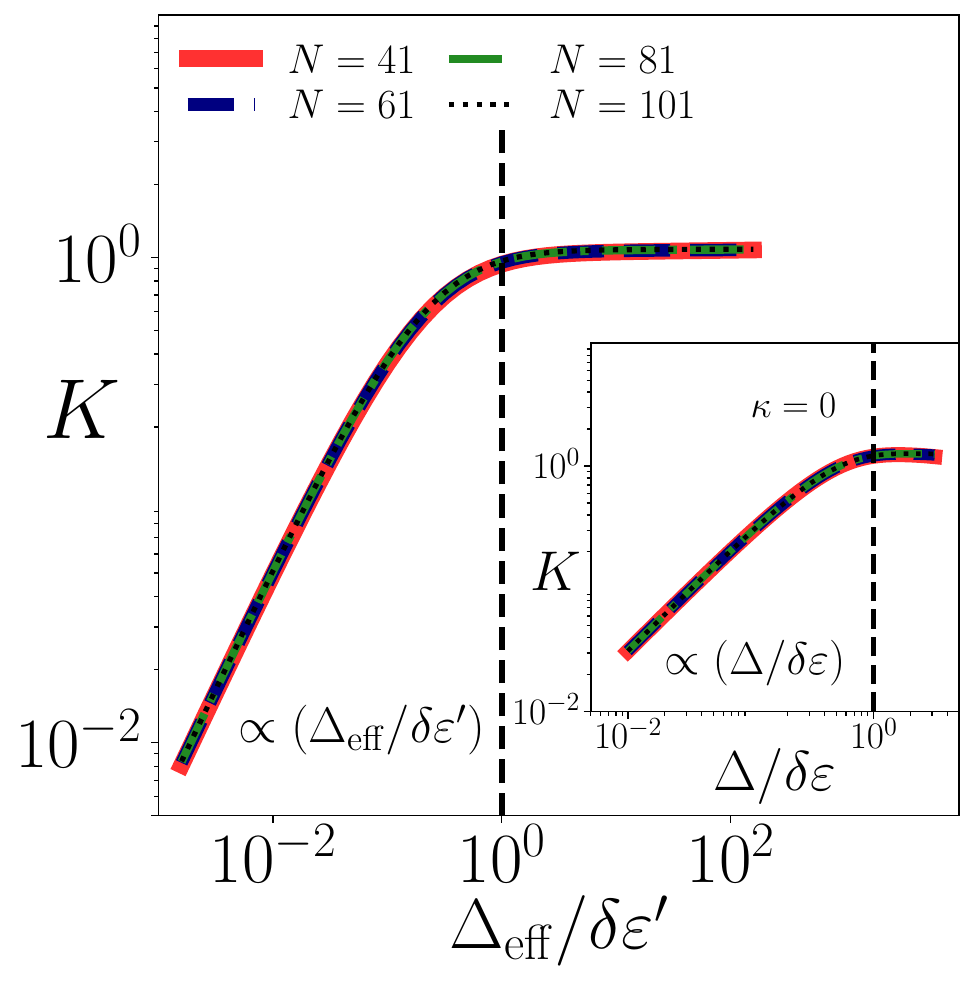}
    \caption{Data collapse of the bulk phase stiffness $K$ as a function of the control parameter $\Delta_{\rm eff}/\delta \varepsilon'$ for different odd $N$'s at $\kappa=0.5$. Inset shows $K$ for a Hermitian nanowire ($\kappa=0$) as a function of $\Delta/\delta\varepsilon$. Remaining parameters are the same as in Fig.~3(d) in the main text.
    }
    \label{Fig:DataCollapseOdd}
\end{figure}
% %~~~~~~~~~~~~~~~~~~~~~~~~~~~~~~~~~~~~~~~~~~~~~~~~~~~~~~~~~
% %~~~~~~~~~~~~~~~~~~~~~~~~~~~~~~~~~~~~~~~~~~~~~~~~~~~~~~~~~

The data collapse plot in the main text [Fig.~3(d)] and here [Fig.~\ref{Fig:DataCollapseOdd}] requires computing the projector onto the occupied states for $\Delta$ well below $\Delta_c$, which is exponentially small in $N$. In this regime, diagonalizing $\cH(\phi)$ in double precision is insufficiently accurate due to the skin effect, especially for longer nanowires, as $\Delta$ itself falls below the double-precision resolution. In order to produce Fig.~3(d) of the main text and Fig.~\ref{Fig:DataCollapseOdd} we instead construct the projector $\mathcal{P}$ without diagonalizing the Hamiltonian, using
\begin{align}
    \mathcal{P}=\sum_{{\rm Re}(E_n)<0} \ket{\psi_n^R}\bra{\psi_n^L}=\frac{1}{2}\left[1-{\rm sign}(\cH)\right],
    \label{Eq:Projector}
\end{align}
where ${\rm sign}(\cH)=\sum_n {\rm sgn}\left[{\rm Re}(E_n)\right]\ket{\psi_n^R}\bra{\psi_n^L}$ is the matrix sign function, which has the same eigenvectors as $\cH$ with each eigenvalue $E_n$ replaced by the sign of its real part, and we used $\sum_n \ket{\psi_n^R}\bra{\psi_n^L}=1$. We obtain the matrix sign function from Newton's iteration $X_{k+1}=(X_k+X_k^{-1})/2$ with $X_0=\cH(\phi)$, which converges to ${\rm sign}(\cH)$ and requires only matrix inversions~\cite{HighamSIAM2008}, and we carry it out with $256$-bit floating-point precision. The bond current of Eq.~(4) of the main text can then be written in terms of the projector $\mathcal{P}$ as $J_j=-{\rm Im} \,{\rm Tr}\left[\tau_zT_+^{\phi}\mathcal{P}_{j+1,j}-\tau_zT_-^{\phi}\mathcal{P}_{j,j+1}\right]$, with $\mathcal{P}_{j,j'}$ being the $2\times2$ block of $\mathcal{P}$ between sites $j$ and $j'$. The stiffness $K$ then follows from the central difference of $J_j$.

%-------------------------
\section{Self-consistent solution for superconductivity in a nanowire-superconductor system} \label{Sec:ProximitySC}
%-------------------------

In the main text, we consider the pairing $\Delta$ of the nanowire and its phase as fixed parameters supplied by a parent superconductor that is not directly present in the calculations. In this section, we explicitly include the parent superconductor as a two-dimensional (2D) conventional spin-singlet $s$-wave superconductor whose order parameter $\Delta_0$ is determined self-consistently and can therefore respond to the presence of the nanowire, in amplitude and phase, both site-dependent. In particular, in Sec.~\ref{Subsec:Setup2Dparent}, we discuss the setup, the self-consistent gap equation, and the induced pairing into the 1D nanowire. Then, in Sec.~\ref{Subsec:PhaseStiffnessSC}, we calculate the phase stiffness of the nanowire when we self-consistently solve for superconductivity in the parent 2D superconductor in the presence of a Peierls phase $\phi$ in the nanowire.

%~~~~~~~~~~~~~~~~~~~~~~~~~~~~~~~~~~~~~~~~~~~~~~~~~~~~~~~~~
% %~~~~~~~~~~~~~~~~~~~~~~~~~~~~~~~~~~~~~~~~~~~~~~~~~~~~~~~~~
\begin{figure}
    \centering
    \includegraphics[width=0.65\textwidth]{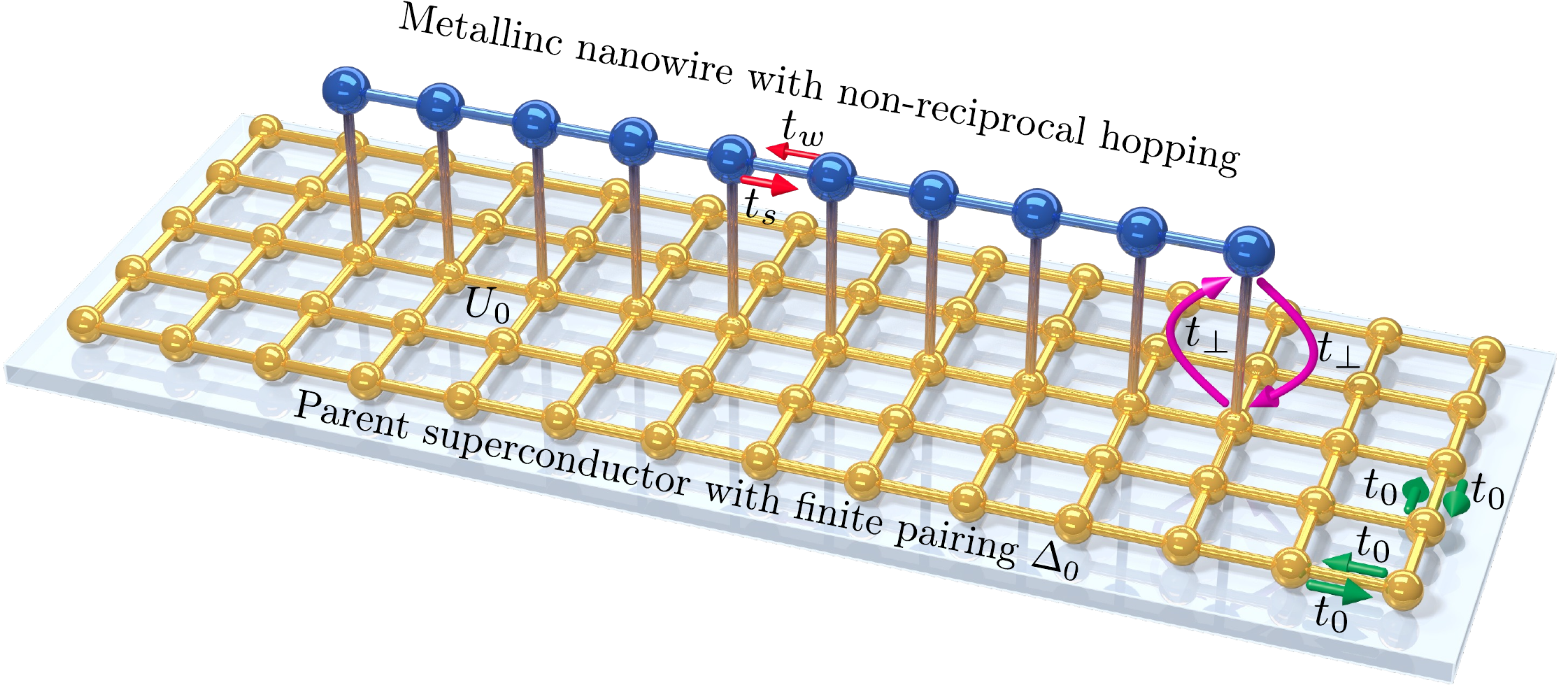}
    \caption{Schematic representation of a 1D metallic nanowire (blue sites) with non-reciprocal hopping $\kappa$, such that the forward and backward hoppings are $t_s=t+\kappa$ and $t_w=t-\kappa$ (red arrows), respectively, in proximity to a 2D superconductor (gold sites) with a superconducting order parameter $\Delta_0$, originating from an onsite attractive interaction $U_0$ and Hermitian hoppings in both directions $t_0$ (green arrows). The metallic nanowire is coupled to the superconductor with a weak reciprocal hopping $t_\perp$ (magenta arrows).
    }
    \label{Fig:ProximityInduced}
\end{figure}
% %~~~~~~~~~~~~~~~~~~~~~~~~~~~~~~~~~~~~~~~~~~~~~~~~~~~~~~~~~
% %~~~~~~~~~~~~~~~~~~~~~~~~~~~~~~~~~~~~~~~~~~~~~~~~~~~~~~~~~

%.....................
\subsection{Setup, gap equation, and induced pairing} \label{Subsec:Setup2Dparent}
%.....................
In Fig.~\ref{Fig:ProximityInduced} we illustrate the setup. The parent superconductor is a square lattice consisting of $L_x \times W$ sites $\vect{r}=(x,y)$ with reciprocal hopping $t_0$ (green arrows) in both $x$- and $y$-directions (gold sites). We consider an on-site attraction $U_0$ at each site of the parent superconductor. We consider periodic boundary conditions for the parent. The nanowire consists of $N$ sites as in the main text, obeying OBC with non-reciprocal hopping $t_s=t+\kappa$ and $t_w=t-\kappa$ (red arrows), and has no superconducting pairing of its own (blue sites). The nanowire lies above row $y_0$ of the parent superconductor, with site $j$ above the parent site $\vect{r}_j=(x_0+j,y_0)$, to which it is coupled by a reciprocal hopping $t_\perp$ (magenta arrows), as shown in Fig.~\ref{Fig:ProximityInduced}. Using the Nambu spinors $\Psi_j=(c_{j\uparrow},c^\dagger_{j\downarrow})^T$ for the nanowire and $\Phi_{\vect{r}}=(a_{\vect{r}\uparrow},a^\dagger_{\vect{r}\downarrow})^T$ for the parent superconductor, we write the mean-field Hamiltonian as
\begin{align}
    H_{\rm F}=&H_{\rm NW}+H_{\rm P} + H_{\rm T}, \\
    H_{\rm NW}=& \sum_{j=1}^{N-1} \left( \Psi^\dagger_j T_+^\phi \Psi_{j+1} + \Psi^\dagger_{j+1} T_-^\phi \Psi_{j} \right), \label{Eq:H_SM} \\
    H_{\rm P}=&\sum_{\vect{r}} \left( \mu_0 \Phi^\dagger_{\vect{r}} \tau_z \Phi_{\vect{r}} + t_0 \Phi^\dagger_{\vect{r}} \tau_z \Phi_{\vect{r}+\hat{x}} +t_0 \Phi^\dagger_{\vect{r}} \tau_z \Phi_{\vect{r}+\hat{y}} +{\rm H.c.} +  \Phi^\dagger_{\vect{r}}  \left[ {\rm Re} [\Delta_0 (\vect{r})]  \tau_x - {\rm Im} [\Delta_0 (\vect{r})] \tau_y\right]\Phi_{\vect{r}}\right), \label{Eq:HParent}  \\
    H_{\rm T}=&t_\perp \sum_{j=1}^{N} \left( \Psi_j^\dagger \tau_z \Phi_{\vect{r}_j} + {\rm H.c.}\right). \label{Eq:HTunnel} 
\end{align}
The Hamiltonian of the nanowire $H_{\rm NW}$ acquires a phase $\phi$ in the hopping terms due to the applied vector potential in the nanowire, which is already embedded in $T^\phi_{\pm}$ as a Peierls phase, as defined in the main text. The parent Hamiltonian $H_{\rm P}$ and the coupling Hamiltonian between the parent and the nanowire $H_{\rm T}$ do not have any $\phi$-dependent terms, as they are not affected by the vector potential directly. The superconducting gap $\Delta_0(\vect{r})$ in the parent Hamiltonian comes from the mean-field decoupling of the onsite attraction $-U_0 \sum_{\vect{r}}n_{\vect{r}\uparrow}n_{\vect{r}\downarrow}$, with $n_{\vect{r}\uparrow,\downarrow}$ being the number operators. We set the chemical potential of the parent superconductor $\mu_0=0$, so that we are at half-filling. However, our results do not depend upon the choice of $\mu_0$, as we can then adjust $U_0$ to obtain the desired pairing strength. We write the full Hamiltonian $H_{\rm F}=\vect{\Psi}^\dagger \cH_{\rm F} \vect{\Psi}$, with $\vect{\Psi}$ collecting all $\Psi_j$ and $\Phi_{\vect{r}}$, such that $\cH_{\rm F}$ is a Bogoliubov-de Gennes~(BdG) matrix of dimensions $2(N+L_xW) \times 2(N+L_xW)$.

In contrast to the assumed fixed $\Delta$ of the main text directly in the nanowire, the order parameter $\Delta_0$ in the parent superconductor is determined self-consistently and is also allowed to have an explicit spatial dependence. In the self-consistent calculation, the complex gap $\Delta_0(\vect{r})$ at each parent superconductor site is determined self-consistently by
\begin{align}
    \Delta_0(\vect{r})=-U_0  \sum_{{\rm Re}(E_n)<0} \psi_n^{R}(\vect{r},e) \left[\psi_n^{L}(\vect{r},h) \right]^*,
    \label{Eq:BdGGapEq}
\end{align}
where $\psi_n^{L,R}$ are the left and right eigenvectors of $\cH_{\rm F}$, respectively, with eigenvalues $E_n$ and normalized as $\psi_m^{L \dagger} \psi_n^R= \delta_{mn}$, where $(\vect{r},e)$ and $(\vect{r},h)$ label the electron and hole components of $\vect{\Psi}$. To obtain the desired bulk value $\Delta_0$, we first perform the self-consistent calculation for an isolated parent superconductor by setting $t_\perp=0$, so that the parent decouples from the nanowire, and its BdG matrix $\cH_{\rm P}$ is Hermitian. In this case $\psi^L=\psi^R$, and Eq.~\eqref{Eq:BdGGapEq} becomes the usual BdG real-space gap equation, which we solve by fixing $U_0$ such that we obtain a uniform gap $\lvert \Delta_0(\vect{r}) \rvert= \Delta_0$. When $t_\perp \neq 0$, the parent superconductor couples to the non-Hermitian nanowire, and we iterate Eq.~\eqref{Eq:BdGGapEq} with the left and right eigenvectors of the full $\cH_{\rm F}$ until $\Delta_0(\vect{r})$ converges. In Fig.~\ref{Fig:2DProximityK}(a) we show the resulting converged $\Delta_0(\vect{r})$ across the parent superconductor for $\phi=0$. We find that $\Delta_0(\vect{r})\simeq\Delta_0$, except near the two ends of the nanowire, where it is enhanced at the left end and suppressed at the right end. Thus, the NH nanowire only influences the parent superconductor at its end points.

Note that Eq.~\eqref{Eq:BdGGapEq} determines $\Delta_0(\vect{r})$ only up to a global phase: $\cH_{\rm F}$ with $\Delta_0(\vect{r})\to e^{i\Theta}\Delta_0(\vect{r})$ is obtained from the original Hamiltonian by the unitary transformation $e^{i\Theta\tau_z/2}$ on every site of both the nanowire and the parent, which commutes with all the hopping terms in Eqs.~\eqref{Eq:H_SM}-\eqref{Eq:HTunnel}. Thus, $e^{i\Theta}\Delta_0(\vect{r})$ is also a solution with the same properties, including currents $J_j$, which we discuss in the next subsection. Since the self-consistent condition does not determine this overall phase, we fix it at each iteration in the self-consistency loop by multiplying $\Delta_0(\vect{r})$ by a global phase factor such that it stays real and positive at a reference site of the parent superconductor, which we choose below the middle of the nanowire. Importantly, this fixing of phase does not affect $J_j$ or $K_j$, and also does not constrain the induced phase differences between the parent sites, so that $\Delta_0(\vect{r})$ remains free to respond to $\phi$.

%~~~~~~~~~~~~~~~~~~~~~~~~~~~~~~~~~~~~~~~~~~~~~~~~~~~~~~~~~
% %~~~~~~~~~~~~~~~~~~~~~~~~~~~~~~~~~~~~~~~~~~~~~~~~~~~~~~~~~
\begin{figure}
    \centering
    \includegraphics[width=0.89\textwidth]{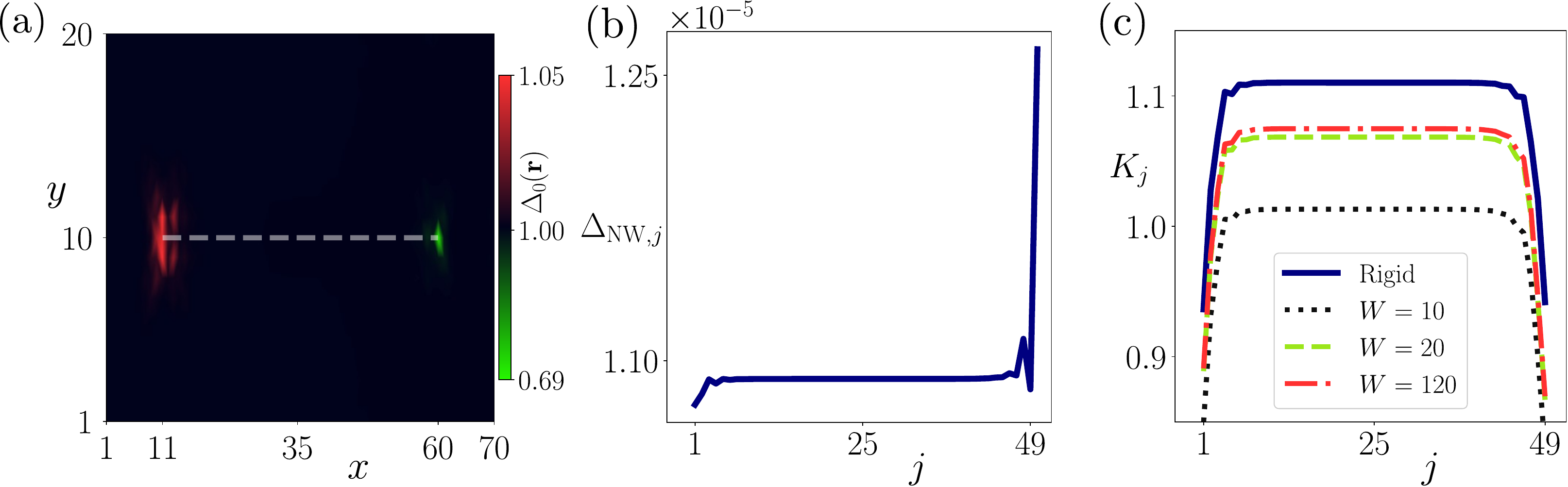}
    \caption{(a) Site-resolved superconducting pairing $\Delta_0(\vect{r})$ in the superconducting parent as a function of the parent site $\vect{r}=(x,y)$ for $\phi=0$ for  $W=20$ and $L_x = 70$ for a nanowire of length $N=50$. Dashed horizontal line marks the position of the nanowire. (b) Induced pairing $\Delta_{{\rm NW},j}$ as a function of the nanowire sites $j$. (c) Phase stiffness $K_j$ as a function of the bond between sites $j$ and $j+1$ along the nanowire for a phase-rigid parent superconductor with $W=120$ (blue), and a phase-flexible parent superconductor with $W=10$ (black), $W=20$ (green), and $W=120$ (red). Here  $\kappa=0.5$, $N=50$, $t_0=1$, $U_0=3.3$~(giving $\Delta_0\simeq1$), $t_\perp=5 \times 10^{-3}$, and $L_x=70$.
    }
    \label{Fig:2DProximityK}
\end{figure}
% %~~~~~~~~~~~~~~~~~~~~~~~~~~~~~~~~~~~~~~~~~~~~~~~~~~~~~~~~~
% %~~~~~~~~~~~~~~~~~~~~~~~~~~~~~~~~~~~~~~~~~~~~~~~~~~~~~~~~~

Next, we compute the induced pairing in the nanowire. To this end, we first note that, since $H_{\rm T}$ couples the nanowire only to the parent sites $\vect{r}_j$, we can integrate out the parent exactly, and then the Green's function of the nanowire reads
\begin{align}
    G_{\rm NW}(z)=\left[z-\cH_{\rm NW} - \Sigma(z) \right]^{-1},
\end{align}
where $\cH_{\rm NW}$ is the BdG matrix of $H_{\rm NW}$ and $\Sigma(z)$ is the resulting self-energy 
\begin{align}
    \Sigma_{jj'}(z)=t^2_\perp \tau_z \left[ (z-\cH_{\rm P})^{-1} \right]_{\vect{r}_j\vect{r}_{j'}} \tau_z.
\end{align}
For a uniform $\Delta_0(\vect{r})=\Delta_0$, $\cH_{\rm P}$ can be written in momentum space as $\cH_{\rm P}(\vect{k})=\xi_{\vect{k}} \tau_z+\Delta_0 \tau_x$, with $\xi_{\vect{k}}=2t_0(\cos k_x +\cos k_y)$ and eigenvalues $\pm \sqrt{\xi_{\vect{k}}^2+\Delta_0^2}$. At energies $|z| \ll \Delta_0$, we can approximate $\Sigma(z)\simeq\Sigma(0)$, and the nanowire is described by $\cH_{\rm NW}+\Sigma(0)$, with
\begin{align}
    \Sigma_{jj'}(0)=\frac{1}{L_x}\sum_{k_x} e^{i k_x (j-j')}\left[ \Delta_{\rm ind}(k_x) \tau_x +h_{\rm ind} (k_x) \tau_z\right],
\end{align}
where $\Delta_{\rm ind}(k_x)$ and $h_{\rm ind} (k_x)$ are the induced pairing in the nanowire and a modification of the kinetic term of the nanowire due to the parent superconductor, respectively. They are explicitly given as 
\begin{align}
    \Delta_{\rm ind}(k_x)=& \frac{t_\perp^2}{W} \sum_{k_y} \frac{\Delta_0}{\Delta_0^2+\xi_{\vect{k}}^2}, \\
    h_{\rm ind}(k_x)=& -\frac{t_\perp^2}{W} \sum_{k_y} \frac{\xi_{\vect{k}}}{\Delta_0^2+\xi_{\vect{k}}^2}.
\end{align}
Since the nanowire and the parent are both at half filling, the Fermi points of the nanowire lie at $k_x=\pm\pi/2$. Thus, at the Fermi points, we obtain the induced pairing for $W\to \infty$ as
\begin{align}
    \Delta=\Delta_{\rm ind}(\pm \pi/2)= \frac{t_\perp^2}{\sqrt{\Delta_0^2+4t_0^2}}.
    \label{Eq:IndDeltaF}
\end{align}
Equation \eqref{Eq:IndDeltaF} is the induced pairing in the nanowire under the assumption of constant pairing in the parent superconductor. 
In Fig.~\ref{Fig:2DProximityK}(b) we show the numerically calculated induced pairing $\Delta_{{\rm NW},j}=\left[ \Sigma_{jj}(0)\right]_{eh}$ as a function of the lattice sites $j$ of the nanowire, using the self-consistent $\Delta_0(\vect{r})$ of Fig.~\ref{Fig:2DProximityK}(a) and also taking into account all renormalization of the kinetic energy in the nanowire. We find that away from the edges, $\Delta_{{\rm NW},j}$ is uniform along the wire and is close to the analytically calculated approximation of Eq.~\eqref{Eq:IndDeltaF}. 
This justifies treating $\Delta$ as a fixed, proximity-induced parameter in the main text.

%.....................
\subsection{Self-consistent phase stiffness} \label{Subsec:PhaseStiffnessSC}
%.....................
Finally, we compute the phase stiffness of the nanowire in the presence of the self-consistent superconducting parent, whose order parameter $\Delta_0(\vect{r})$ is allowed to respond to the external vector potential even though the vector potential is only present in the nanowire. To this end, we recall the definition of the phase stiffness $K_j$ as given in Eq.~(4) in the main text and write it as the central difference of the bond current $J_j$ in the nanowire as
\begin{align}
    K_j=\frac{J_j(\delta \phi)-J_j(-\delta \phi)}{2 \delta \phi}.
\end{align}
We utilize the left and right eigenvectors of $\cH_{\rm F}$ of the full system to compute the bond current $J_j$ and phase stiffness $K_j$ in the nanowire.

We consider two cases. First, a phase-rigid case, similar to the case considered in the main text. In this case, we keep $\Delta_0(\vect{r})$ fixed at the self-consistent solution achieved for $\phi=0$, so that the phase of the parent superconductor cannot respond to $\phi$. Second, we consider a phase-flexible case, in which we solve the self-consistent gap Eq.~\eqref{Eq:BdGGapEq} for each $\phi=\pm \delta \phi$, such that the superconducting pairing $\Delta_0(\vect{r})$ is allowed to respond to $\phi$ in both amplitude and phase. In Fig.~\ref{Fig:2DProximityK}(c), we plot the resulting $K_j$ for both cases. In both cases, we find a constant phase stiffness developing across the nanowire.
In the phase-flexible case, $K_j$ decreases slightly (black, green, and red) in Fig.~\ref{Fig:2DProximityK}(c), compared to the phase-rigid case (blue). In fact, we find that $K_j$ in the phase-flexible case approaches that of the phase-rigid case as the parent superconductor becomes wider; see $W=10$ (black), $W=20$ (green), and $W=120$ (red) curves in Fig.~\ref{Fig:2DProximityK}(c), with all three parent superconductors having the same length $L_x$, while the phase stiffness in the phase-rigid case remains almost the same for different parent dimensions (not shown). The main conclusion of this section is thus that the phase stiffness of the nanowire persists even when the order parameter of the parent superconductor is determined fully self-consistently. Thus, the approximation we consider in the main text, using a phase-rigid $\Delta$, is validated by these findings. Since the self-consistent parent changes $K_j$ by only a few percent, we further fix $\Delta$ in the main text to avoid computationally intensive simulations.

%-------------------------
\section{Non-Hermitian \texorpdfstring{$p$}{p}-wave superconductor} \label{Sec:p-waveSC}
%-------------------------
In the main text, we consider uniform $s$-wave pairing for discussing all the results. In this section, we discuss a 1D NH spinless $p$-wave superconductor with non-reciprocal hopping, and we obtain very similar findings to those in the main text. This establishes that our results are generally valid for superconductors, independent of their pairing symmetry. Below, we report these results for a nanowire with spinless $p$-wave superconductivity, assumed to be proximity-induced from a parent superconductor, just as in the main text.

The Hamiltonian of a 1D spinless $p$-wave superconductor with non-reciprocal hopping reads in a spinless fermion basis $\psi_j=(c_j,c^\dagger_j)^T$ as~\cite{AroucaPRBL2023}
\begin{align}
    H_p=\sum_{j=1}^{N-1}\left[ t_s c_j^\dagger c_{j+1}+ t_w c_{j+1}^\dagger c_{j}+\Delta_p \left(c_j^\dagger c_{j+1}^\dagger + c_{j+1}c_j \right) \right]= \frac{1}{2} \sum_{jj'} \psi_j^\dagger (\cH_p)_{jj'}\psi_{j'},
    \label{Eq:p-waveHamiltonian}
\end{align}
where $t_{s,w}=t\pm\kappa$ as defined in the main text for an $s$-wave superconductor, $\Delta_p$ is the amplitude of the $p$-wave pairing, and $\cH_p$ is the BdG matrix of $H_p$. The electron and hole blocks of $\cH_p$ are $h_e$ and $h_h=-h_e^T$ of Eq.~\eqref{eq:hehh}, as for the $s$-wave pairing. However, the pairing in this case now acts between neighboring sites. The eigenvalue equation $\cH_p \vect{\psi} =E 
\vect{\psi}$ under OBC reads
\begin{align}
    E\vect{\psi}_j=(T_++i\Delta_p \tau_y) \vect{\psi}_{j+1} + (T_--i\Delta_p \tau_y) \vect{\psi}_{j-1},
    \label{Eq:pwaveEigenvalue}
\end{align}
with $\vect{\psi}_j=(\psi_j^e,\psi_j^h)^T$, the hopping blocks $T_+={\rm diag}(t_s,-t_w)$ and $T_-={\rm diag}(t_w,-t_s)$, and with the boundary condition $\vect{\psi}_{0}=\vect{\psi}_{N+1}= \vect{0}$. For $\Delta_p=0$, the eigenvalues are real and two-fold degenerate, and the electron and hole eigenstates are localized at opposite ends, as discussed in Sec.~\ref{Sec:Deltazero}. For $\Delta_p\neq0$, the pairing couples each electron level to the degenerate hole level. 
The eigenvalues then form a loop around $E=0$ in the complex energy plane, creating a point gap, as illustrated in Fig.~\ref{Fig:Kitaev}(a), where we plot the eigenvalues of the Hamiltonian in Eq.~\eqref{Eq:p-waveHamiltonian} in the ${\rm Re}(E) \mhyphen {\rm Im}(E)$ plane. Within the point gap, the system also now supports Majorana end states at $E \simeq 0$~\cite{AroucaPRBL2023}, as it is topologically non-trivial.

%~~~~~~~~~~~~~~~~~~~~~~~~~~~~~~~~~~~~~~~~~~~~~~~~~~~~~~~~~
% %~~~~~~~~~~~~~~~~~~~~~~~~~~~~~~~~~~~~~~~~~~~~~~~~~~~~~~~~~
\begin{figure}
    \centering
    \includegraphics[width=0.62\textwidth]{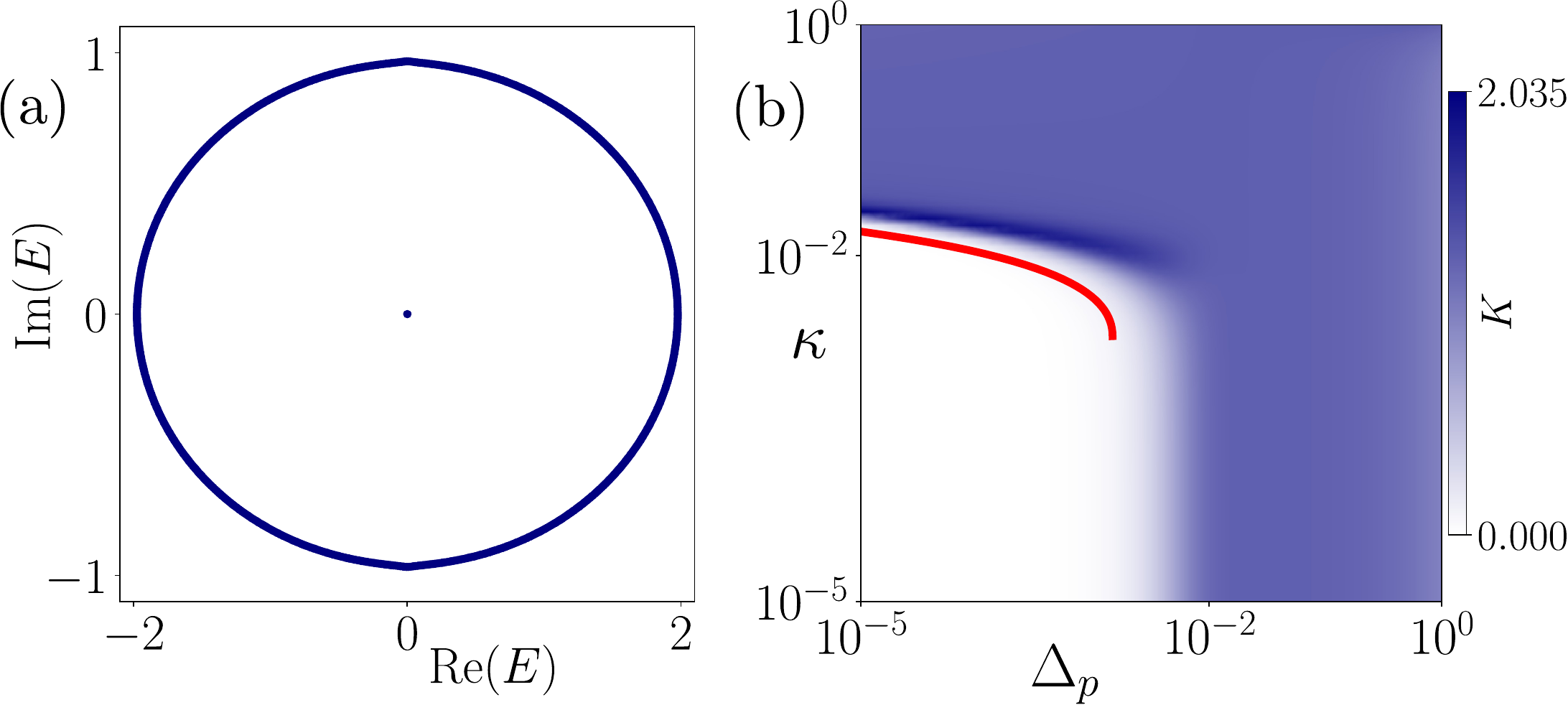}
    \caption{(a) Energy spectra of the OBC system in the complex energy plane ${\rm Re}(E)\mhyphen {\rm Im}(E)$ exhibiting a large point gap for a $p$-wave superconductor. The system also hosts two Majorana end states (one at each end of the nanowire) at $E=0$. (b) Bulk phase stiffness $K$ in the $\Delta_p \mhyphen  \kappa$ plane. The red curve marks $\Delta_{p,c}$. Here, $\Delta_p=10^{-5}$ and $\kappa=0.5$ for panel (a), and $N=500$ for both panels.
    }
    \label{Fig:Kitaev}
\end{figure}
% %~~~~~~~~~~~~~~~~~~~~~~~~~~~~~~~~~~~~~~~~~~~~~~~~~~~~~~~~~
% %~~~~~~~~~~~~~~~~~~~~~~~~~~~~~~~~~~~~~~~~~~~~~~~~~~~~~~~~~

Next, we discuss the crossover scale for spinless $p$-wave pairing, at which the eigenvalues become complex, and the point gap in the spectrum starts to open. For this, we follow the prescription discussed in Sec.~\ref{Sec:DeltaNonzero}. We use the ansatz $\vect{\psi}_j= \beta^j \vect{v}_p$ in Eq.~\eqref{Eq:pwaveEigenvalue}, which gives $\cH_p(\beta)\vect{v}_p=E\vect{v}_p$, with
\begin{align}
    \cH_p (\beta)= (T_++i \Delta_p \tau_y) \beta +(T_--i \Delta_p \tau_y) \beta^{-1}= \begin{pmatrix}
        h_e(\beta) & \Delta_p \zeta \\
        -\Delta_p \zeta & h_h(\beta)
    \end{pmatrix},
    \label{Eq:Hbetapwave}
\end{align}
where $h_{e,h}(\beta)$ are already given in Eq.~\eqref{Eq:Hbeta} and $\zeta=\beta - \beta^{-1}$. However, unlike the $s$-wave pairing in Eq.~\eqref{Eq:Hbeta}, which is onsite pairing, the bond pairing $\Delta_p$ enters with the factor $\zeta$ that depends on $\beta$. For a non-zero $\vect{v}_p$, we require
\begin{align}
    {\rm det} \left[ E-\cH_p(\beta)\right]=\left[E- h_e(\beta) \right] \left[E- h_h(\beta) \right]+\Delta_p^2 \zeta^2=0.
    \label{Eq:non-zeroSolpwave}
\end{align}
Equation~\eqref{Eq:non-zeroSolpwave} is unchanged for $\beta \to - 1/\beta$, thus its roots come in pairs $(\beta,-1/\beta)$, just as in Sec.~\ref{SubSec:ExactDelta}. We label them as $|\beta_1|\le |\beta_2| \le 1 \le|\beta_3| \le |\beta_4|$, with $\beta_3=-1/\beta_2$ and $\beta_4=-1/\beta_1$, such that $\zeta_3=\zeta_2$ and $\zeta_4=\zeta_1$, where $\zeta_i=\beta_i- \beta_i^{-1}$. Then, we consider the trial solution $\vect{\psi}_j=\sum_{i=1}^4 c_i \beta_i^j\vect{v}_{p,i}$, where $\vect{v}_{p,i}$ solves Eq.~\eqref{Eq:Hbetapwave} for $\beta=\beta_i$, with $\vect{v}_{p,1,2}=(d_{1,2},-\Delta_p \zeta_{1,2})^T$, $\vect{v}_{p,3,4}=(\Delta_p \zeta_{2,1},d_{2,1})^T$, and $d_i=E-h_h(\beta_i)$. Invoking the boundary condition: $\vect{\psi}_0=\vect{\psi}_{N+1}=\vect{0}$, we can then construct a determinant $D_p$ of the $4 \times4$ matrix with columns $(\vect{v}_{p,i},\beta_i^{N+1}\vect{v}_{p,i})^T$, just as in Eq.~\eqref{Eq:DetEqs-wave}. For a non-zero solution, we need $D_p=0$, which gives us the condition 
\begin{align}
    \left(\beta_2^{N+1} - \beta_1^{N+1}\right) \left(\beta_4^{N+1} - \beta_3^{N+1}\right) = -R_p^2 \left(\beta_3^{N+1} - \beta_1^{N+1}\right) \left(\beta_4^{N+1} - \beta_2^{N+1}\right),
    \label{Eq:BetaEqnExtpwave}
\end{align}
where $R_p=\Delta_p (\zeta_1d_2 -\zeta_2 d_1)/(d_1d_2+\Delta_p^2 \zeta_1\zeta_2)$. We note here that Eq.~\eqref{Eq:BetaEqnExtpwave} has the same form as Eq.~\eqref{Eq:BetaEquationExact}, but with $R^2$ replaced by $-R_p^2$. The minus sign stems from the odd parity of the $p$-wave pairing, which changes sign when the two sites $j$ and $j+1$ are exchanged. Thus, the off-diagonal entries of $\cH_p(\beta)$ in Eq.~\eqref{Eq:Hbetapwave}, $\Delta_p\zeta$ and $-\Delta_p\zeta$, have opposite signs, and their product $-\Delta_p^2\zeta^2$ replaces $\Delta^2$ of the $s$-wave case. 

Next, we expand $R_p$ for small pairing, $\Delta_p \ll \kappa$, just as in Sec.~\ref{SubSec:SmallDelta}. We define $w=\beta+\beta^{-1}$, so that $h_e(\beta)-h_h(\beta)=2tw$, and then from Eq.~\eqref{Eq:non-zeroSolpwave}, we obtain $E-h_e(\beta_i)=-\Delta_p^2 \zeta_i^2/d_i$. Thus, $d_i=2tw_i - \Delta_p^2 \zeta_i^2/d_i \simeq 2tw_i$. Now, neglecting $\Delta_p^2\zeta_1\zeta_2$ compared to $d_1d_2 \simeq 4t^2 w_1 w_2$, we obtain
\begin{align}
    R_p\simeq\frac{\Delta_p(\zeta_1 w_2 -\zeta_2 w_1)}{2t w_1w_2}=- \frac{i\Delta_p \tilde{t}^2}{2t^2 \kappa} f_p(q),
    \label{Eq:Rapproxpwave}
\end{align}
where $f_p(q)=t \kappa \sin 2q/(\kappa^2 +\tilde{t}^2 \cos^2 q )$ and we have used the relations $\zeta_{1,2}=-(2/\tilde{t})(\kappa \cos q \pm i t \sin q)$ and $w_{1,2}=(2/\tilde{t})(t \cos q \pm i \kappa \sin q)$, such that $\zeta_1 w_2 - \zeta_2w_1=-4i \sin 2q$ and $w_1w_2=(4/\tilde{t}^2)(\kappa^2 + \tilde{t}^2 \cos^2 q)$. Then, we insert the roots $\beta_{1,2}=e^{-\eta \mp iq}$ and $\beta_{3,4}=-e^{\eta \mp iq}$ and $R_p^2$ of Eq.~\eqref{Eq:Rapproxpwave} in Eq.~\eqref{Eq:BetaEqnExtpwave}, and take the square root to obtain, for $\eta N \gg 1$,
\begin{align}
    \sin \left[(N+1)q \right] =& \pm \frac{i^N}{2} \frac{\Delta_p}{\Delta_{p,c}} f_p(q), \label{Eq:Sineq-pwave} \\
    \Delta_{p,c}=&\frac{2t^2 \kappa}{t_s\tilde{t}}e^{-\eta N}. \label{Eq:CricDeltapwave}
\end{align}
Here, Eqs.~\eqref{Eq:Sineq-pwave} and \eqref{Eq:CricDeltapwave} are the spinless $p$-wave analogs of Eqs.~\eqref{Eq:Sinqequation} and \eqref{Eq:criDeltaSM} that we obtained for the spin-singlet $s$-wave case. Here, $\Delta_{p,c}$ is the crossover scale of the $p$-wave nanowire. The pre-factor of $\Delta_{p,c}$ is chosen as a convention as in Sec.~\ref{SubSec:SmallDelta}.
%in such a way that the weight $f_p$ is one at its maximum, at $|E|=E_*= 2 \tilde{t}\kappa/\sqrt{t^2 + \kappa^2}$. Also, at $\Delta_p=\Delta_{p,c}$, the largest electron-hole coupling $|R_p|=\Delta_p\tilde{t}^2/(2t^2 \kappa)$ equals the attenuation $e^{-\eta (N+1)}$ of a non-superconducting (i.e.~at $\Delta_p=0$) skin mode across the nanowire. 
For $\Delta_p \ll \Delta_{p,c}$, the right-hand side of Eq.~\eqref{Eq:Sineq-pwave} is small, and the levels are close to the real axis. For $\Delta_p \gg \Delta_{p,c}$, $q=\theta- i \delta$ becomes complex. Thus, $\Delta_{p,c}$ marks the onset of the point gap in the case of a $p$-wave nanowire. %Note that this is a crossover scale, but not an exact transition scale, as the point gap grows linearly as the specific ... 

Finally, we discuss the bulk phase stiffness $K$ for the spinless $p$-wave nanowire. As in the main text, we add a Peierls phase to the hopping blocks of the nanowire and compute $K$ using Eq.~(4) in the main text. We show the bulk phase stiffness as a function of $\Delta_p$ and $\kappa$ in Fig.~\ref{Fig:Kitaev}(b). The red curve marks the crossover scale $\Delta_p=\Delta_{p,c}(\kappa,N)$. Below this crossover, $K$ is small, but above it, $K$ rises steeply toward its saturated value, thereby further motivating this crossover as the relevant one. Taken together, we observe very similar behavior for a spinless $p$-wave nanowire and a spin-singlet $s$-wave nanowire: the nanowire becomes phase-rigid for pairing orders of magnitude smaller than in the Hermitian nanowire ($\kappa=0$).

\end{onecolumngrid}

\end{document}